\documentclass[onecolumn,11pt]{IEEEtran}%�����С��10pt,11pt,12pt
\usepackage{amssymb}
\usepackage{amsmath}
\usepackage{cases}
\usepackage{pslatex}
\usepackage{amsfonts,color,morefloats}
\usepackage{amssymb,amsmath,latexsym,amsthm}
\usepackage{hyperref}
\usepackage{multirow}
\usepackage{makecell}
\usepackage{amsfonts}
\usepackage{tikz}
\usetikzlibrary{mindmap}
\usetikzlibrary{chains}
\usepackage{indentfirst}
\usepackage{amsmath}
\usepackage{amsthm}
\usepackage{array}
\usepackage{amssymb}
\usepackage{color}
\usepackage{graphicx}
\usepackage[para]{threeparttable}
\usepackage{geometry}
\usepackage{verbatim}
\usepackage{framed}
\usepackage{bm}
\usepackage{arydshln}
\usepackage[mathscr]{eucal}
\usepackage{nicematrix}
\usepackage{dutchcal}
\newcommand{\wt}{{\mathrm{wt}}}

\newcommand{\tr}{{\mathrm{Tr}}}

\newcommand{\gf}{{\mathbb{F}}}

\newcommand{\C}{{\mathcal{C}}}

\newcommand{\vv}{\mathbf v}

\newcommand{\cc}{\mathbf c}
\newcommand{\BB}{\mathcal{B}}
\newcommand{\EE}{\mathcal{E}}

\newcommand{\vct}[1]{\mathbf{#1}}

\DeclareMathOperator{\N}{N}
\DeclareMathOperator{\Syn}{Syn}
\DeclareMathOperator{\DeepHoles}{DH}

\newtheorem{theorem}{Theorem}
\newtheorem{lemma}{Lemma}
\newtheorem{proposition}{Proposition}
\newtheorem{corollary}{Corollary}

\newtheorem{definition}{Definition}
\newtheorem{example}{Example}

\begin{document}

\title{Generalized Covering Radii and Deep Holes of a Family of Antiprimitive Narrow-Sense BCH Codes in odd Characteristic}
\author{Ketong Ren, Haode Yan*, Cuiling Fan, Chunming Tang
\thanks{Ketong Ren and Cuiling Fan are with the School of Mathematics, Southwest Jiaotong University, Chengdu, 611756, China (e-mail: rktswjtu@163.com; e-mail: fcl@swjtu.edu.cn).}
\thanks{Haode Yan is with the School of Science, Harbin Institute of Technology, Shenzhen, 518055, PR China (Corresponding author) (e-mail: yanhd@hit.edu.cn).}
\thanks{Chunming Tang is with the School of Information Science and Technology, Southwest Jiaotong University, Chengdu, 611756, China (e-mail: tangchunmingmath@163.com) }
}

\maketitle

\begin{abstract}
    This paper investigates the generalized covering radii, deep holes and coset leader weight distribution of the antiprimitive narrow-sense BCH code of length \(q+1\) and designed distance \(3\) over \(\mathbb{F}_q\), where \(q>3\) is an odd prime power. Its covering radius is $4$ for $q\in\{5,7\}$ and $3$ for $q\ge 9$. Its $t$-th generalized covering radius is $4$ for every $t\ge 2$. For $q>7$, we characterize all deep hole syndromes. We give direct criteria when exactly one syndrome component is zero and use the roots of an associated cubic when both components are nonzero. For the same values of $q$, explicit parametrization and Lagrange interpolation yield exactly one representative for each deep hole coset. Counting secant incidences in the projective syndrome space gives the number of projective deep hole syndromes and hence the numbers of deep hole cosets and deep hole vectors. For $q=3^m>7$, the counts have closed forms that depend on the parity of $m$. For $q>7$ in characteristic greater than $3$, the formulas involve two quadratic character sums over $\mathbb{F}_q$. Together with direct computations for $q=5$ and $q=7$, these results yield the complete coset leader weight enumerator for every odd prime power $q>3$.
\end{abstract}


% {\bf Mathematics Subject Classification: } 94B05, 11T71
\section{Introduction}\label{sec:Intro}
     Let \(q\) be a prime power and let \(\mathcal C\) be an \([n,k]\) linear code over \(\mathbb F_q\). The Hamming distance between two words \(\mathbf u,\mathbf v\in\mathbb F_q^n\) is $d(\mathbf u,\mathbf v)=\operatorname{wt}(\mathbf u-\mathbf v)$. The error distance of a received word \(\mathbf v\) to \(\mathcal C\) is
        \[ d(\mathbf v,\mathcal C)=\min_{\mathbf c\in\mathcal C}d(\mathbf v,\mathbf c)=\min_{\mathbf c\in\mathcal C}\operatorname{wt}(\mathbf v-\mathbf c). \]
    Computing the error distance is essentially equivalent to solving the maximum likelihood decoding problem. The covering radius of \(\mathcal C\) is the maximum error distance
        \[ \rho(\mathcal C)=\max_{\mathbf v\in\mathbb F_q^n}d(\mathbf v,\mathcal C). \]
    Equivalently, it is the least integer \(r\) such that the Hamming balls of radius \(r\) centered at the codewords cover \(\mathbb F_q^n\). The covering radius has a natural generalization in which several syndromes are generated simultaneously by a common set of parity-check columns. The generalized covering radii of a linear code is defined as follows.
    \begin{definition}[{\cite[Definition~1]{tCRIT21}}]\label{def:tCR}
        Let $\mathcal{\C}$ be an $[n,k]$ linear code over $\mathbb{F}_q$ with a full-rank parity-check matrix $H\in\mathbb{F}_q^{(n-k)\times n}$. For an integer $t\ge 1$, the $t$-th generalized covering radius $\rho_t(\mathcal{\C})$ is the smallest nonnegative integer $r$ such that, for every $s_1,\ldots,s_t\in\mathbb{F}_q^{n-k}$, there exists a common set $I\subseteq\{1,\ldots,n\}$ with $|I|\le r$ satisfying $ \{s_1,\ldots,s_t\}\subseteq \langle H_I\rangle_{\mathbb{F}_q}$. Equivalently,
        \begin{equation}\label{eq:tCR}
            \rho_t(\mathcal{C})=\max_{s_1,\ldots,s_t\in\mathbb{F}_q^{n-k}}\min_{\substack{I\subseteq\{1,\ldots,n\}\\\{s_1,\ldots,s_t\}\subseteq \langle H_I\rangle_{\mathbb{F}_q}}}|I|.
        \end{equation}
        Here $H_I$ is the submatrix consisting of the columns of $H$ indexed by $I$, and $\langle H_I\rangle_{\mathbb{F}_q}$ denotes their $\mathbb{F}_q$-linear span.
    \end{definition}
    In particular, when $t=1$, $\rho_1(\mathcal{C})$ is exactly the covering radius $\rho(\mathcal{C})$. A received word $\vct v$ whose error distance attains this value is called a deep hole of $\C$; that is, $d(\vct v,\C)=\rho(\C)$. Let $\vct v\in\gf_q^n$. The weight of the coset $\vct v + \C$ is defined by 
        $$\operatorname{wt}(\mathbf v+C)=\min_{\mathbf c\in \C}\operatorname{wt}(\mathbf v+\mathbf c)=d(\mathbf v,C).$$ 
    A coset leader is a choice of an element $\vct l\in\gf_q^n$ of minimal weight in its coset, i.e., $\operatorname{wt}(\vct l) = \operatorname{wt}(\vct l + \C)$. A coset may have several leaders, all of the same weight. In minimum-distance decoding, each gives a minimum-weight error pattern for any received word in that coset. Let \(N_i(\mathcal C)\) count the cosets of weight \(i\), or equivalently the leaders of weight \(i\) when one leader is chosen per coset. The coset leader weight distribution is the sequence \(\bigl(N_i(\mathcal C)\bigr)\), and its weight enumerator is \(\sum_{i=0}^{\rho(\mathcal C)} N_i(\mathcal C)Z^i\).
    In particular, the deep hole cosets are precisely those with coset leader weight \(\rho(\mathcal C)\). For classifying cosets and deep holes, we say that two vectors $\vv$ and $\mathbf w$ are equivalent if there exist $\lambda\in\gf_q^*$ and $\cc\in\C$ such that $ \mathbf w=\lambda\vv+\cc$. Clearly, this equivalence relation preserves the error distance to $\C$ and hence the coset leader weight. In this paper, we investigate the covering radius, deep holes, and coset leader weight distribution of the antiprimitive narrow-sense BCH code \(\mathcal C_{(q,q+1,3,1)}\) of length \(q+1\) and designed distance \(3\), where \(q\ge4\) is odd.

    The covering radius is a fundamental geometric measure of a linear code's space-covering capability, with applications in data compression and decoding~\cite{HaradaO2004,OrozcoJ2024}. Generalized covering radii quantify trade-offs among latency and access complexity in linear database querying and relate to generalized Hamming weights~\cite{tCRIT21,Wei1991}. Computing the covering radius is NP-hard and co-NP-hard for general linear codes~\cite{McLoughlin1984} and remains challenging even for well-structured codes~\cite{ShiTO2022,ShiHO2023,ShiLHO2025}. For a code with covering radius \(\rho\), deep hole syndromes are precisely those outside every span of at most \(\rho-1\) parity-check columns~\cite{FangXZ2025,Kaipa2017,ZhangWK2020,ZhangW2023}. The complete coset leader weight distribution extends this analysis to all distances by counting cosets of each minimum Hamming weight. It also determines the probability of correct maximum-likelihood decoding on a \(q\)-ary symmetric channel~\cite{BlokhuisPS2022,EzaharMM1987}.

    Exact covering radii are known for perfect, simplex, generalized Reed--Solomon, selected Reed--Muller, Melas, and generalized Zetterberg codes~\cite{GaoEtAl2023,GillotLangevin2024,HuffmanPless2003,ShiTO2022,ShiLHO2025}. deep hole classifications cover several classical codes and certain Reed--Solomon-type families~\cite{FangXZ2025,HellesethMattson1985,Rothaus1976,Kaipa2017,ZhangWK2020}. Complete coset leader weight distributions are known for selected Reed--Muller, projective Reed--Solomon, and completely regular codes~\cite{DavydovEtAl2021,Hou1994,Maiorana1991,RifaZinoviev2010}. Methods include reductions using related parity-check matrices~\cite{Helleseth1979} and coset leader enumeration via Gr\"obner representation \cite{BorgesBME2018}. Explicit distributions are known for some ternary cyclic codes ~\cite{Velikova2005,VelikovaB2005}. Distributions for several constacyclic codes were studied\cite{VelikovaB2008}. Double- and triple-error-correcting primitive binary BCH codes of length \(2^m-1\) (\(m\ge5\)) have covering radii \(3\) and \(5\), respectively~\cite{GorensteinEtAl1960,Helleseth1978}. Their parity extensions have radii \(4\) and \(6\), respectively, and coset leader weight distributions are known for all four families~\cite{Charpin1994,CharpinHellesethZinoviev2006}. For each fixed \(t\ge2\) and sufficiently large \(m\), primitive binary BCH codes of designed distance \(2t+1\) have covering radius \(2t-1\)~\cite{Cohen1997,KavutTutdere2019}. Few results address covering radii, deep holes, and coset leader weight distributions of BCH codes over finite fields of odd characteristic.
    
    BCH codes combine prescribed minimum-distance guarantees with efficient algebraic encoding and decoding, underpinning applications in communication and storage~\cite{DingLi2024,HuffmanPless2003}. Parameter studies of antiprimitive BCH codes of length \(q^s+1\) over \(\mathbb F_q\) have yielded many optimal codes~\cite{ZhuEtAl2022}. Certain families of length \(q+1\) are linear complementary dual, admit \(3\)-transitive automorphism groups and support Witt spherical geometry designs~\cite{LiuEtAl2022}. Tang and Ding constructed an infinite family of \(4\) designs from the supports of minimum-weight codewords of the antiprimitive narrow-sense BCH codes \cite{TangDing2021}. The covering radii and coset structures of antiprimitive narrow-sense BCH codes remain less systematically researched. We therefore investigate its the covering radius, deep holes, and complete coset leader weight distribution.
    
    Throughout this paper, let \(q>3\) be an odd prime power. This paper is organized as follows. Section~\ref{sec:Pre} introduces the notation and reviews the necessary preliminaries. Section~\ref{sec:GCR} determines the generalized covering radii of \(\mathcal C_{(q,q+1,3,1)}\). For \(q>7\), Section~\ref{sec:DH} characterizes the deep hole syndromes and gives explicit representatives for all deep hole cosets. Section~\ref{sec:CLWD} counts these cosets and derives the complete coset leader weight distribution. Section~\ref{sec:con} concludes this paper.

\section{Preliminary}\label{sec:Pre}
This section gives notations and recalls the coding and geometric tools used to study covering radii, deep holes, and coset leader weight distributions. We first give some notations. Throughout, \(q\ge4\) is an odd prime power, and \(\mathbb F_q\) denotes the finite field of order \(q\). Let \(\xi\) be a primitive element of \(\mathbb F_{q^2}\). Then we have
    \[ \mathbb F_{q^2}^*=\langle \xi \rangle,~\mathbb F_q^*=\langle\xi^{q+1}\rangle \text{ and } U_{q+1}=\{x\in\mathbb F_{q^2}^*:x^{q+1}=1\}=\langle \xi^{q-1}\rangle. \]
For any \(z\in\mathbb F_{q^2}\), denote $z^q$ by $\bar z$. In particular, \(\overline u=u^{-1}\) for \(u\in U_{q+1}\). Let $\tr$ denote trace function from $\gf_{q^2}$ to $\gf_q$, which is defined as
    $$\tr(z)=\tr_{\mathbb F_{q^2}/\mathbb F_q}(z)=z+\bar z,$$
and $\N$ denote the norm function from $\gf_{q^2}$ to $\gf_q$, which is:
    \[\N(z)=\N_{\mathbb F_{q^2}/\mathbb F_q}(z)=z\bar z. \]
Let $w=\xi^{\frac{q+1}{2}}$. Then \(w^2=\xi^{q+1}\), \(\overline w=-w\), and \(\{1,w\}\) is an \(\mathbb F_q\)-basis of \(\mathbb F_{q^2}\). 

\subsection{BCH Codes}
    Let \(n\ge2\) satisfy \(\gcd(n,q)=1\). Under the polynomial representation, every cyclic code \(\mathcal C\) of length \(n\) over \(\mathbb F_q\) has the form
        \[ \C=\langle g(X)\rangle\subseteq \mathbb F_q[X]/(X^n-1), \]
    where \(g(X)\) is its unique monic generator polynomial dividing \(X^n-1\). Choose a primitive \(n\)-th root of unity \(\mathbcal{e}\in\mathbb F_{q^{\operatorname{ord}_n(q)}}\). For each integer \(i\), denote by \(m_{\mathbcal{e}^i}(X)\) the minimal polynomial of \(\mathbcal{e}^i\) over \(\mathbb F_q\).
    For \(2\le\delta\le n\), the narrow-sense BCH code \(\mathcal C_{(q,n,\delta,1)}\) is the cyclic code with generator polynomial
        \[ g_{(q,n,\delta,1)}(X)=\operatorname{lcm}\bigl(m_{\mathbcal{e}}(X),m_{\mathbcal{e}^2}(X),\ldots,m_{\mathbcal{e}^{\delta-1}}(X) \bigr), \]
    where the least common multiple is taken in \(\mathbb F_q[X]\).
    
    In this paper, we take \(n=q+1\) and \(\delta=3\). BCH code of such length is called antiprimitive \cite{Ding2016}. In this section, let \(u=\xi^{q-1}\) be the fixed generator of \(U_{q+1}\) and take \(\mathcal{e}=u\). Since \(u\ne u^{-1}\) and the four elements \(u,u^{-1},u^{2},u^{-2}\) are distinct for \(q\ge4\), \(M_{u}(X)\) and \(M_{u^{2}}(X)\) are distinct irreducible quadratic polynomials. Consequently,
        \[ g_{(q,q+1,3,1)}(X)=\operatorname{lcm}\bigl(m_{u}(X),m_{u^{2}}(X)\bigr)=m_{u}(X)m_{u^{2}}(X). \]
    The generator polynomial therefore has degree four, giving $\dim_{\mathbb F_q}\mathcal C_{(q,q+1,3,1)}=q-3.$

    With the notations fixed above, an extension-field parity-check matrix of \(\mathcal C_{(q,q+1,3,1)}\) is
    \[ H_{(q,q+1,3,1)}=
        \begin{pmatrix}
            1 & u   & u^{2} & \cdots & u^{q}\\
            1 & u^{2} & u^{4} & \cdots & u^{2q}
        \end{pmatrix}. \]
    Expanding the entries with respect to an \(\mathbb F_q\)-basis of \(\mathbb F_{q^2}\) yields a \(4\times(q+1)\) parity-check matrix of rank four over \(\mathbb F_q\).

\subsection{Covering Radii and Coset Representatives}

    We first recall two basic properties.
    \begin{lemma}\label{lem:CR_PCmatrix}\cite[Theorem 11.1.2]{HuffmanPless2003}
        If $\C$ is an $[n,k]$ linear code over $\gf_q$ with parity check matrix $H$, then $\rho(\C)$ is the smallest number such that every non-zero vector in $\gf_q^{n-k}$ is a combination of $\rho(\C)$ or fewer columns of $H$.
    \end{lemma}
    
    \begin{lemma}\cite{tCRIT21}\label{lem:t_CR_PCmatrix}
        For any $t\in\mathbb{Z}^{+}$, the $t$-th generalized covering radius of a linear code $\mathcal{\C}$ satisfies:
        $$\rho_1(\mathcal{\C})\leqslant \rho_2(\mathcal{\C})\leqslant \cdots \leqslant \rho_{n-k}(\mathcal{\C})=\rho_{s}(\mathcal{C})=n-k, \quad s\in\mathbb{Z}^{+},\ s>n-k.$$
    \end{lemma}
    
    For the ordinary covering radius \(\rho=\rho_1\), we also recall the following known lower bound.
    \begin{lemma}\label{lem:rho_lower_bound}\cite{Ren2026}
    Let $q\ge4$ be a prime power. It holds that
            \[\rho(\C_{(q,q+1,3,1)})\ge3.\]
    \end{lemma}
    To study the error distances and describe the cosets explicitly, we next introduce the syndrome representation of \(\C_{(q,q+1,3,1)}\). For $\mathbf v=(v_0,\ldots,v_q)\in\gf_q^{q+1}$, let $v(X)=\sum_{j=0}^{q}v_jX^j.$ Then the syndrome of \(\vct v\) with respect to \(\C_{(q,q+1,3,1)}\) is
        \[ \operatorname{Syn}(\mathbf v)=H_{(q,q+1,3,1)}\mathbf v^{\mathsf T}=\bigl(v(u),v(u^2)\bigr). \]
    For any $\mathbf v,\mathbf e\in\gf_q^{q+1}$, $\operatorname{Syn}(\mathbf e)=\operatorname{Syn}(\mathbf v)$ if and only if $\mathbf v-\mathbf e\in\C_{(q,q+1,3,1)}$. It follows that, for every $\mathbf v\in\gf_q^{q+1}$,
    \begin{equation}\label{eq:distance}
        d(\mathbf v,\C_{(q,q+1,3,1)})=\min_{\mathbf e\in\gf_q^{q+1},\operatorname{Syn}(\mathbf e)=\operatorname{Syn}(\mathbf v)}\wt(\mathbf e).
    \end{equation}
    To construct explicit representatives of the syndromes, we use Lagrange interpolation on $\Omega=\{u,u^{-1},u^2,u^{-2}\}$. Since $u$ has order $q+1\geqslant5$, these four elements are distinct. Define
    \begin{align}\label{eq:lagrange-basis}
        L_u(X)=\frac{1}{(u-u^{-1})(u-u^2)(u-u^{-2})}(X-u^{-1})(X-u^2)(X-u^{-2}).
    \end{align}
    $L_{u^{-1}}$, $L_{u^2}$ and $L_{u^{-2}}$ are defined similarly. For $(a,b)\in \gf_{q^2}^2$, let
    \begin{equation}\label{eq:interpolation-polynomial}
        F_{a,b}(X)=aL_u(X)+a^qL_{u^{-1}}(X)+bL_{u^2}(X)+b^qL_{u^{-2}}(X).
    \end{equation}
    Let $F_{a,b}(X)=\sum_{j=0}^{3}f_j(a,b)X^j$, and put
    \begin{equation}\label{eq:representative}
        \vct e(a,b)=\bigl(f_0(a,b),f_1(a,b),f_2(a,b),f_3(a,b),0,\ldots,0\bigr),
    \end{equation}
    where the last $q-3$ coordinates are zero. Formula~\eqref{eq:representative} gives explicit coset representatives in the original BCH coordinates.

    \begin{lemma}\label{lem:interpolation}
    For every $(a,b)\in\gf_{q^2}^{2}$, the polynomial $F_{a,b}$ belongs to $\gf_q[X]$ and has degree at most three. Moreover, $\mathbf e(a,b)\in\gf_q^{q+1}$ and
        \[ \operatorname{Syn}\bigl(\mathbf e(a,b)\bigr)=(a,b). \]
    Consequently, every syndrome has a representative supported on coordinates $0,1,2,3$.
    \end{lemma}
    \begin{proof}
        It is easy to check that for every $z\in\Omega$ we have $\overline{L_z}(X)=L_{\bar z}(X)$. The $q$-th power of $F_{a,b}$ therefore interchanges the terms defining $F_{a,b}$ in pairs, giving $\overline{F_{a,b}}=F_{a,b}$. Thus all coefficients of $F_{a,b}$ lie in $\gf_q$. Since each $L_z$ has degree three, $\deg F_{a,b}\leqslant3$. By Lagrange interpolation, $L_z(z)=1$ and $L_z(h)=0$ for distinct $z,h\in\Omega$. Hence $F_{a,b}(u)=a$, $F_{a,b}(u^2)=b$ and consequently
            \[ \operatorname{Syn}\bigl(\mathbf e(a,b)\bigr)=\bigl(F_{a,b}(u),F_{a,b}(u^2)\bigr)=(a,b). \]
        The support assertion follows from the definition of $\mathbf e(a,b)$.
    \end{proof}

\subsection{Character Sums}
In this subsection, we recall and derive the character-sum formulas used in Section \ref{sec:CLWD} to determine the complete coset leader weight distribution.
Let $\chi_q^{(2)}$ denote the quadratic character of $\gf_q$, extended to zero by
    \[ \chi_q^{(2)}(x)=\begin{cases}
        -1, & x \text{ is a nonsquare in } \gf_q^*,\\
        0,  & x=0,\\
        1,  & x \text{ is a square in } \gf_q^*.
    \end{cases}\]
    When $p\equiv1\pmod 3$, fix a generator $\xi^{\frac{q^2-1}{p-1}}$ of $\gf_p^*$ and let $\zeta_3=e^{2\pi i/3}\in\mathbb{C}$. Define the cubic character $\chi_p^{(3)}$ of $\gf_p$ by
    \[ \chi_p^{(3)}(x)=
        \begin{cases}
            0, & x=0,\\
            \zeta_3^{\,j}, & x=\xi^{j\frac{q^2-1}{p-1}},\quad 0\le j\le p-2.
    \end{cases}\]
In particular, $\chi_p^{(3)}(x)=1$ if and only if $x$ is a nonzero cube in $\gf_p$. Finally, for any two multiplicative characters $\psi$ and $\psi'$ of $\gf_p^*$, extend both characters by assigning the value zero at $0$. Their Jacobi sum is
    \[ J(\psi,\psi')=\sum_{x\in\gf_p}\psi(x)\psi'(1-x). \]
If $\psi$ is nontrivial, then $\sum_{x\in\gf_p}\psi(x)=0$.

We first evaluate a quadratic character sum over triples whose coordinates have a prescribed sum.
\begin{lemma}\label{lem:sum_x1x2x3eqt}
    For every \(t\in\mathbb F_q\), it holds that
        \[ \sum_{\substack{x_1,x_2,x_3\in\mathbb F_q\\x_1+x_2+x_3=t}}\chi_q^{(2)}(x_1x_2x_3)=q\,\chi_q^{(2)}(-1)\,\chi_q^{(2)}(t). \]
\end{lemma}
\begin{proof}
    Set \(y_1=x_1+x_2\), so that \(x_3=t-y_1\). Then
        \[ \sum_{x_1+x_2+x_3=t}\chi_q^{(2)}(x_1x_2x_3)=\sum_{y_1\in\mathbb F_q}\chi_q^{(2)}(t-y_1)\sum_{x_1+x_2=y_1}\chi_q^{(2)}(x_1x_2). \]
    An easy calculation gives
    $$\sum_{x_1+x_2=y_1}\chi_q^{(2)}(x_1x_2)=
    \begin{cases}
        (q-1)\chi_q^{(2)}(-1), y_1=0,\\
        -\chi_q^{(2)}(-1),y_1\ne0.
    \end{cases}$$
    Therefore
    \[ \begin{aligned}
        \sum_{x_1+x_2+x_3=t}\chi_q^{(2)}(x_1x_2x_3)&=\chi_q^{(2)}(t)\sum_{x_1+x_2=0}\chi_q^{(2)}(x_1x_2)+\sum_{y_1\neq0}\chi_q^{(2)}(t-y_1)\sum_{x_1+x_2=y_1}\chi_q^{(2)}(x_1x_2)\\
            &=\chi_q^{(2)}(-1)\left((q-1)\chi_q^{(2)}(t)-\sum_{y_1\neq0}\chi_q^{(2)}(t-y_1)\right) \\
            &=\chi_q^{(2)}(-1)\bigl((q-1)\chi_q^{(2)}(t)+\chi_q^{(2)}(t)\bigr)\\
            &=q\,\chi_q^{(2)}(-1)\,\chi_q^{(2)}(t).
    \end{aligned} \]
\end{proof}

Another quadratic character sum arises from \(X^3+1\), and its prime-field evaluation for \(p\equiv1\pmod{3}\) uses the Jacobi sum identities in the next two lemmas.
\begin{lemma}[{\cite[Theorem~2.3]{BerndtEvans1979}}]\label{lem:jacobi-quadratic}
    Let $p$ be an odd prime and let $\psi$ be a nontrivial multiplicative character of $\gf_p^*$. Then
        \[ J\bigl(\psi,\chi_p^{(2)}\bigr)=\psi(4)J(\psi,\psi). \]
\end{lemma}

\begin{lemma}[{\cite[Theorem~3.3]{BerndtEvans1979}}]\label{lem:cubic-jacobi-evaluation}
Let $p$ be an odd prime with $p\equiv1\pmod 3$. Let $n_1$ satisfying $n_1\equiv1\pmod 3$ and $n_2>0$ be two integers determined by $p=n_1^2+3n_2^2$ and put $z=n_1+n_2\sqrt{-3}\in\mathbb C$. Then
    \[ J\bigl(\chi_p^{(3)},\chi_p^{(2)}\bigr)\in\{-z,-\overline{z}\}. \]
Moreover, the sextic character $\eta=(\chi_p^{(3)})^2\chi_p^{(2)}$ satisfies
    \[ J\bigl(\chi_p^{(3)},\chi_p^{(2)}\bigr)=\chi_p^{(2)}(-1)\,J\bigl(\eta,\chi_p^{(2)}\bigr). \]
\end{lemma}

The parameter \(z\) also appears in the third-moment formula for Kloosterman sums at square arguments when \(p\equiv1\pmod{3}\).
\begin{lemma}[{\cite[Theorem~1.2]{Jouve2008}}]\label{lem:jouve-third-moment}
Let $q=p^m$, where $p>3$ is prime, and let $\varphi$ be a nontrivial additive character of $\gf_q$. For $a\in\gf_q$, define the Kloosterman sum
    \[ K(a;q)=\sum_{x\in\gf_q^*}\varphi(x+\frac ax). \]
Then
    \[ \sum_{y\in\gf_q}K(y^2;q)^3=\kappa^m q^2+q\bigl(2q\chi_q^{(2)}(-1)+\chi_q^{(2)}(-1)(\iota_1^m+\iota_2^m)+2\bigr), \]
where
    \[ (\kappa,\iota_1,\iota_2)=\begin{cases}
        (-1,p,-p), & p\equiv2\pmod3,\\
        (1,z^2,\overline{z}^{\,2}), & p\equiv1\pmod3.
    \end{cases} \]
In the second case, $z$ is as in Lemma~\ref{lem:cubic-jacobi-evaluation}.
\end{lemma}

For a fixed squarefree cubic polynomial $f\in\gf_p[X]$, where $p$ is an odd prime, the corresponding quadratic character sum can be evaluated by counting rational points on an elliptic curve over $\gf_p$. More precisely, for each integer $s\geqslant 1$, let
    \[ \Gamma_{p,s}(f) =\sum_{x\in\gf_{p^s}}\chi_{p^s}^{(2)}\bigl(f(x)\bigr). \]
Since $f$ is fixed, we can denote $\Gamma_{p,s}(f)$ as $\Gamma_{p,s}$. Let $E/\gf_p$ be the elliptic curve with equation $y^2=f(x)$, and put $N_{p,s}=\#E(\gf_{p^s})$. For each $x\in\gf_{p^s}$, there are $1+\chi_{p^s}^{(2)}\bigl(f(x)\bigr)$ choices of $y$. Including the point at infinity gives
    \[ N_{p,s}=p^s+1+\Gamma_{p,s}. \]
The point-count formula over finite extensions \cite[Ch.~V, \S~2]{Silverman2009} therefore gives
    \begin{equation}\label{eqt:gammapn}
        \Gamma_{p,s}=-\alpha^s-\beta^s,
    \end{equation}
where $\alpha$ and $\beta$ are the complex roots of $T^2+\Gamma_{p,1}T+p=0$. Expanding the powers of these roots gives the following explicit formula (see also \cite{YMT23}).
    \begin{equation}\label{eqt:gammapn_fml}
        \Gamma_{p,s}=\frac{(-1)^{s+1}}{2^{s-1}}\sum_{k=0}^{\lfloor \frac{s}{2}\rfloor}(-1)^k\binom{s}{2k}\Gamma_{p,1}^{\,s-2k}\bigl(4p-\Gamma_{p,1}^{\,2}\bigr)^k.
    \end{equation}
In particular, if $\Gamma_{p,1}=0$, then
    \begin{equation}\label{eqt:gammapn_0}
        \Gamma_{p,s}=\begin{cases}
            -2(-p)^{\frac{s}{2}}, & s\text{ is even},\\
            0,            & s\text{ is odd}.
        \end{cases}
    \end{equation}

We next define two specific character sum for $q=p^m$ which will be used in Section~\ref{sec:CLWD}, which are
    \[\Lambda_1=\sum_{x\in\gf_q}\chi_q^{(2)}(x^3+1) \quad \text{and} \quad \Lambda_2=\sum_{x\in\gf_q}\chi_q^{(2)}\bigl(x(x-1)(x+3)\bigr).\]
When $p>3$, both defining polynomials are squarefree, so the preceding formulas apply with $s=m$. The following lemma evaluates $\Lambda_1$.

\begin{lemma}\label{lem:gamma1-evaluation}
Let $q=p^m$, where $p$ is an odd prime and $m\geqslant 1$. When $p\equiv 1\pmod 3$, let $n_1,n_2$ and $z$ be as in Lemma~\ref{lem:cubic-jacobi-evaluation}. Then
    \[ \Lambda_1=\begin{cases}
        0, & p=3,\\[2pt]
        0, & p\equiv 2\pmod 3 \text{ and } m\text{ is odd},\\[2pt]
        -2(-p)^{\frac{m}{2}}, & p\equiv 2\pmod 3 \text{ and } m\text{ is even},\\[2pt]
        -\bigl(z^m+\overline{z}^{\,m}\bigr), & p\equiv 1\pmod 3.
    \end{cases}\]
\end{lemma}
\begin{proof}
If $p=3$, 
    \[ \Lambda_1=\sum_{x\in\gf_q}\chi_q^{(2)}(x^3+1)=\sum_{x\in\gf_q}\chi_q^{(2)}(x+1)^3=\sum_{x\in\gf_q}\chi_q^{(2)}(x+1)=0. \]

Suppose now that $p>3$ and take $f(X)=X^3+1$, so that $\Lambda_1=\Gamma_{p,m}$. If $p\equiv 2\pmod 3$, $X^3$ permutes $\gf_p$, and hence
    \[ \Gamma_{p,1}=\sum_{y\in\gf_p}\chi_p^{(2)}(y+1)=0. \]
The two cases for $p\equiv 2\pmod 3$ follow from \eqref{eqt:gammapn_0}.

If $p\equiv 1\pmod 3$, then for each $y\in\gf_p$, the equation $x^3=y$ has $1+\chi_p^{(3)}(y)+\overline{\chi_p^{(3)}(y)}$
solutions in $\gf_p$. Here $\overline{\chi_p^{(3)}(y)}$ denotes the complex conjugate of the cubic character value $\chi_p^{(3)}(y)$. Since this value is
either zero or a cube root of unity, we have $\overline{\chi_p^{(3)}(y)}=(\chi_p^{(3)}(y))^2$ or every $y\in\gf_p$. Then 
    \[ \begin{aligned}
        \Gamma_{p,1}&=\sum_{x\in\gf_p}\chi_p^{(2)}(x^3+1)=\sum_{y\in\gf_p}(1+\chi_p^{(3)}(y)+\overline{\chi_p^{(3)}(y)})\chi_p^{(2)}(y+1)\\
                    &=\sum_{y\in\gf_p}\chi_p^{(2)}(y+1)+\sum_{y\in\gf_p}\chi_p^{(3)}(y)\chi_p^{(2)}(y+1)+\sum_{y\in\gf_p}\overline{\chi_p^{(3)}(y)}\chi_p^{(2)}(y+1)\\
                    &=\sum_{y\in\gf_p}\chi_p^{(3)}(y)\chi_p^{(2)}(y+1)+\sum_{y\in\gf_p}\overline{\chi_p^{(3)}(y)}\chi_p^{(2)}(y+1)
    \end{aligned} \]
Note that $\chi_p^{(3)}(-1)=1$ when $p\equiv 1\pmod 3$. Replacing $y$ by $-y$ gives
    $$\sum_{y\in\gf_p}\chi_p^{(3)}(y)\chi_p^{(2)}(y+1)=\sum_{y\in\gf_p}\chi_p^{(3)}(-y)\chi_p^{(2)}(-y+1)=J(\chi_p^{(3)},\chi_p^{(2)}).$$
Since $\overline{\chi_p^{(2)}(y+1)}=\chi_p^{(2)}(y+1)$, we have
    $$\sum_{y\in\gf_p}\overline{\chi_p^{(3)}(y)}\chi_p^{(2)}(y+1)=\overline{\sum_{y\in\gf_p}\chi_p^{(3)}(y)\chi_p^{(2)}(y+1)}=\overline{J(\chi_p^{(3)},\chi_p^{(2)})}.$$
Then
    $$\Gamma_{p,1}=J(\chi_p^{(3)},\chi_p^{(2)})+\overline{J(\chi_p^{(3)},\chi_p^{(2)})}=2\operatorname{Re}J\bigl(\chi_p^{(3)},\chi_p^{(2)}\bigr)=-2n_1,$$
where the last equality follows from Lemma~\ref{lem:cubic-jacobi-evaluation}. Therefore, we have $T^2+\Gamma_{p,1}T+p=(T-z)(T-\bar z)$, where $z$ is given in Lemma~\ref{lem:cubic-jacobi-evaluation}. Thus the two roots \(\alpha,\beta\) in \eqref{eqt:gammapn} are \(z\) and \(\bar z\). Taking \(s=m\) in \eqref{eqt:gammapn} gives
    \[ \Lambda_1=\Gamma_{p,m}=-(z^m+\bar z^{\,m}). \]
\end{proof}

To evaluate $\Lambda_2$ for $q=p^m$ with $p>3$, take $f(X)=X(X-1)(X+3)$. Then $\Lambda_2=\Gamma_{p,m}(f)$, which is determined by the prime-field value $\Gamma_{p,1}(f)$ through \eqref{eqt:gammapn_fml} with $s=m$. For each $s\geqslant 1$, let
    \[ \lambda_{p,s}^{(1)}=\sum_{x\in\gf_{p^s}}\chi_{p^s}^{(2)}\bigl(x(x+1)(x-3)\bigr) \]
be the character sum in \cite[eq.~(7)]{YMT23}. Since
$f(-x)=-x(x+1)(x-3)$, the substitution $x\mapsto -x$ gives
    \[ \Gamma_{p,s}(f)=\chi_{p^s}^{(2)}(-1)\lambda_{p,s}^{(1)}. \]
In particular, for $3<p<1000$ with $p\equiv 3\pmod 4$, $\Gamma_{p,1}(f)$ is the negative of the corresponding value of $\lambda_{p,1}^{(1)}$ in \cite[Table~II]{YMT23}. For other primes $p>3$, the initial value can be obtained by summing over $\gf_p$. For example, Table~II of \cite{YMT23} gives $\lambda_{11,1}^{(1)}=4$, so $\Gamma_{11,1}(f)=-4$. For $q=11^m$, substituting this value into \eqref{eqt:gammapn_fml} yields
    \[ \Lambda_2=-\sum_{k=0}^{\lfloor m/2\rfloor}(-1)^k\binom{m}{2k}\,2^{m-2k+1}7^k. \]

\subsection{Factorization a class of Cubics}
In this subsection, we classify the cubics \(X^3-\varepsilon_1 X+\varepsilon_0\) which will be used in Section \ref{sec:DH} by their factorization over \(\mathbb{F}_q\), parametrizing the coefficient pairs \((\varepsilon_1,\varepsilon_0)\) and identifying the \(\mathbb{F}_q\)-roots in each case. First, define $\mathcal{E}_0\subseteq\gf_q^2$ as follows.
    \begin{itemize}
        \item If $q\equiv 1\pmod 3$, set $G=\{\eta\in\gf_q^*:\eta^{(q-1)/3}\ne 1\}$, and put
                \[ \mathcal{E}_0 = \{(0,-\eta):\eta\in G\} \cup \{(3\delta,-\eta-\delta^3/\eta):\delta\in\gf_q^*,\ \eta\in G\}. \]
        \item If $q\equiv 2\pmod 3$, put
                \[\mathcal E_0=\left\{\left(3\xi^{(q+1)j_1},-\tr(\xi^{3j_1+(q-1)j_2})\right):
                    \begin{array}{l}
                        0\le j_1\le q-2, 0\le j_2\le q, 3\nmid j_2
                    \end{array}
                \right\}.\]
        \item If $\operatorname{char}\gf_q=3$, let $\mathcal{E}_0=\{(\eta^2,\eta^3\delta):\eta\in\gf_q^*,\ \delta\in\gf_q,\ \tr_{\gf_q/\gf_3}(\delta)\ne 0\}.$
    \end{itemize}
Define
    $$\begin{aligned}
        &\mathcal{E}_1=\{(\gamma,\eta)\in\gf_q\times\gf_q^*: \chi_q^{(2)}(\eta)=-1\}; \\
        &\mathcal{E}_2=\{\gamma\in\gf_q:3\gamma\ne 0\},~\mathcal{R}_2(\gamma)=\{\gamma,-2\gamma\};\qquad \mathcal{E}_3=\{\gamma\in\gf_q:3\gamma=0\},~\mathcal{R}_3(\gamma)=\{\gamma\};\\
        &\mathcal{E}_4=\{(\gamma_1,\gamma_2)\in\gf_q^2:(\gamma_1-\gamma_2)(2\gamma_1+\gamma_2)(\gamma_1+2\gamma_2)\ne 0\}, \mathcal{R}_4(\gamma_1,\gamma_2)=\{\gamma_1,\gamma_2,-\gamma_1-\gamma_2\}.
    \end{aligned}$$
The following lemma establishes the correspondence between these sets and the five possible factorization types of $X^3-\varepsilon_1X+\varepsilon_0$, together with the corresponding $\mathbb F_q$-roots.
\begin{lemma}\label{lem:families}
   For $\varepsilon_1,\varepsilon_0\in\gf_q$, the factorization types and $\gf_q$-roots of $X^3-\varepsilon_1X+\varepsilon_0$ are classified as follows.
   \begin{enumerate}
      \item $X^3-\varepsilon_1X+\varepsilon_0$ is irreducible over $\gf_q$ if and only if $(\varepsilon_1,\varepsilon_0)\in\mathcal{E}_0$.
      \item $X^3-\varepsilon_1X+\varepsilon_0$ has exactly one simple $\gf_q$-root and an irreducible quadratic factor if and only if there exists $(\gamma,\eta)\in\mathcal{E}_1$ such that
            \[ \varepsilon_1=\frac{3\gamma^2+\eta}{4} \quad \text{and}\quad \varepsilon_0=\frac{\gamma(\eta-\gamma^2)}{4}. \]
         Its unique $\gf_q$-root is $\gamma$.
      \item $X^3-\varepsilon_1X+\varepsilon_0$ has a double $\gf_q$-root and a distinct simple $\gf_q$-root if and only if there exists $\gamma\in\mathcal{E}_2$ such that
         \[ \varepsilon_1=3\gamma^2 \quad \text{and}\quad \varepsilon_0=2\gamma^3. \]
         The double root is $\gamma$, and the simple root is $-2\gamma$.
      \item $X^3-\varepsilon_1X+\varepsilon_0$ has a triple root if and only if there exists $\gamma\in\mathcal{E}_3$ such that
         \[ \varepsilon_1=0 \quad \text{and}\quad \varepsilon_0=-\gamma^3. \]
         Its triple root is $\gamma\in\gf_q$.
      \item $X^3-\varepsilon_1X+\varepsilon_0$ has three distinct $\gf_q$-roots if and only if there exists $(\gamma_1,\gamma_2)\in\mathcal{E}_4$ such that
         \[ \varepsilon_1=\gamma_1^2+\gamma_1\gamma_2+\gamma_2^2 \quad \text{and}\quad \varepsilon_0=\gamma_1\gamma_2(\gamma_1+\gamma_2). \]
         Its three distinct $\gf_q$-roots are $\{\gamma_1,\gamma_2,-(\gamma_1+\gamma_2)\}$.
\end{enumerate}
Every monic cubic of the form $X^3-\varepsilon_1X+\varepsilon_0\in\gf_q[X]$ belongs to exactly one of these five types.
\end{lemma}
\begin{proof}
A cubic over $\gf_q$ is irreducible if and only if it has no root in $\gf_q$.
\begin{enumerate}
    \item Suppose first that the characteristic is not $3$, and let $\varepsilon_1=3\delta$ with $\delta\in\gf_q$. If $\delta=0$, then $X^3+\varepsilon_0$ is irreducible if and only if $q\equiv1\pmod3$ and $-\varepsilon_0$ is a noncube in $\gf_q^{*}$. This is because, if $q\equiv2\pmod3$, cubing is bijective on $\gf_q$; if $q\equiv1\pmod3$, the cubic has a root precisely when $-\varepsilon_0$ is zero or a cube in $\gf_q^{*}$. This gives exactly the part of $\mathcal{E}_0$ with $\varepsilon_1=0$.
    Assume henceforth that $\delta\ne0$. For $x\ne0$, it holds that 
      \begin{equation}\label{eq:identity_cube}
         \left(x+\frac{\delta}{x}\right)^3-3\delta\left(x+\frac{\delta}{x}\right)=x^3+\frac{\delta^3}{x^3}.
      \end{equation}
    If $X^3-3\delta X+\varepsilon_0$ is irreducible, its roots are the distinct elements $a,a^q,a^{q^2}\in\gf_{q^3}$. Clearly $\Delta_0=(a-a^q)(a-a^{q^2})(a^q-a^{q^2})\in\gf_q^{*}$. Then the discriminant of $X^3-3\delta X+\varepsilon_0$ which is $27(4\delta^3-\varepsilon_0^2)$ is a nonzero square. Consequently,
        \[ \chi_q^{(2)}(\varepsilon_0^2-4\delta^3)=\chi_q^{(2)}(-3). \]
    Since $\chi_q^{(2)}(-3)=1$ exactly when $q\equiv1\pmod3$, under the irreducibility assumption, the roots of $X^2+\varepsilon_0X+\delta^3$ lie in $\gf_q^{*}$ when $q\equiv1\pmod3$, and are distinct conjugate elements of $\gf_{q^2}\setminus\gf_q$ when $q\equiv2\pmod3$.
      \begin{itemize}
            \item Suppose that $q\equiv1\pmod3$. For an irreducible cubic, denote the two roots of $X^2+\varepsilon_0X+\delta^3$ by $\eta,\delta^3/\eta\in\gf_q^{*}$. If $\eta=\theta^3$ for some $\theta\in\gf_q^{*}$, \eqref{eq:identity_cube} gives a $\gf_q$-root $\theta+\delta/\theta$ of the cubic, a contradiction. Hence $\eta$ is a noncube in $\gf_q^{*}$, and
                    \[ (\varepsilon_1,\varepsilon_0)=\left(3\delta,-\eta-\frac{\delta^3}{\eta}\right)\in\mathcal{E}_0. \]
                Conversely, let $\delta\in\gf_q^{*}$ and let $\eta\in\gf_q^{*}$ be a noncube, with $\varepsilon_1=3\delta$ and $\varepsilon_0=-\eta-\delta^3/\eta$. Suppose that the cubic has a root $\alpha\in\gf_q$. The roots of $Y^2-\alpha Y+\delta$ lie in $\gf_{q^2}$; denote them by $x,\delta/x$ with $x\in\gf_{q^2}^{*}$, so that $\alpha=x+\delta/x$. The identity \eqref{eq:identity_cube} gives $x^3+\frac{\delta^3}{x^3}=-\varepsilon_0$ and $x^3\frac{\delta^3}{x^3}=\delta^3$. Thus $x^3$ and $\delta^3/x^3$ are the roots of $X^2+\varepsilon_0X+\delta^3$, and $\eta\in\left\{x^3,\frac{\delta^3}{x^3}\right\}$. 
                Interchanging $x$ and $\delta/x$ if necessary, we may assume $\eta=x^3$. Then we have $\eta^2=\N(x)^3$, yielding that $\eta=\left(\frac{\N(x)^2}{\eta}\right)^3$. This contradicts the assumption that $\eta$ is a noncube in $\gf_q^{*}$. Therefore the cubic is irreducible.
            \item Suppose that $q\equiv2\pmod3$. For an irreducible cubic, a root $v\in\gf_{q^2}\setminus\gf_q$ of $X^2+\varepsilon_0X+\delta^3$ satisfies $\N(v)=\delta^3$ and $\varepsilon_0=-\tr(v)$. If $v=l^3$ with $l\in\gf_{q^2}^{*}$, then $\N(l)^3=\delta^3$. Cubing is bijective on $\gf_q$, so $\N(l)=\delta$. Consequently, $l+\frac{\delta}{l}=l+\bar l\in\gf_q$ is a root of the cubic, again a contradiction. Hence $v$ is a noncube in $\gf_{q^2}^{*}$.
                Since $\delta\in\gf_q^*$, set $\delta=\xi^{(q+1)j_1}$ with $0\le j_1\le q-2$. Then the elements of norm $\delta^3$ are precisely
                    \[ \xi^{3j_1+(q-1)j_2} \text{ with } 0\le j_2\le q. \]
                As $q-1\equiv1\pmod3$, such an element is a noncube in $\gf_{q^2}^{*}$ if and only if $3\nmid j_2$. Together with $\varepsilon_1=3\xi^{j_1(q+1)}$ and $\varepsilon_0=-\tr(v)$, this proves the necessity of the stated parametrization of $\mathcal{E}_0$.
               Conversely, take parameters $j_1,j_2$ from this part of $\mathcal{E}_0$, so that
                    \[ \varepsilon_1=3\xi^{(q+1)j_1} \quad\text{and}\quad \varepsilon_0=-\tr(\xi^{3j_1+(q-1)j_2}). \]
                Put $\delta=\xi^{(q+1)j_1}$ and $v=\xi^{3j_1+(q-1)j_2}$. Then $v$ is a noncube in $\gf_{q^2}^{*}$ and $\N(v)=\delta^3$. Since every element of $\gf_q^{*}$ is a cube in $\gf_q$, we have $v\notin\gf_q$. Moreover,
                    \[ X^2+\varepsilon_0X+\delta^3=(X-v)(X-\bar v). \]
                If the cubic had a root $\alpha\in\gf_q$, choose a root $x\in\gf_{q^2}^{*}$ of $Y^2-\alpha Y+\delta$. The same identity shows that $x^3,\delta^3/x^3$ are the roots of $X^2+\varepsilon_0X+\delta^3$. Therefore $v\in\left\{x^3,\frac{\delta^3}{x^3}\right\}$, contradicting that $v$ is a noncube in $\gf_{q^2}^{*}$. Thus the cubic is irreducible.
        \end{itemize}
        Now suppose that the characteristic is $3$. If $\varepsilon_1=0$, cubing is bijective on $\gf_q$, so $X^3+\varepsilon_0$ has a $\gf_q$-root and is reducible. If $\varepsilon_1$ is a nonsquare, the $\gf_3$-linear map $x\mapsto x^3-\varepsilon_1x$ is bijective, so the cubic again has a $\gf_q$-root. If $\varepsilon_1$ is a nonzero square, set $\varepsilon_1=\alpha^2$ with $\alpha\in\gf_q^{*}$. Substituting $X=\alpha Z$ gives
            \[ \alpha^{-3}\bigl((\alpha Z)^3-\varepsilon_1(\alpha Z)+\varepsilon_0\bigr)=Z^3-Z+\frac{\varepsilon_0}{\alpha^3}. \]
        The image of $Z\mapsto Z^3-Z$ is $\ker\tr_{\gf_q/\gf_3}$. Hence the cubic is irreducible if and only if
            \[ \tr_{\gf_q/\gf_3}(\frac{\varepsilon_0}{\alpha^3})\ne0. \]
        These are exactly the pairs in the characteristic-$3$ part of $\mathcal{E}_0$. This proves both directions of the first item.

       \item Since the coefficient ov $X^2$ vanishes, any factorization with a linear factor $X-\gamma$ over $\gf_q$ has the form
            \[ f(X)=(X-\gamma)\left(X^2+\gamma X+\frac{\gamma^2-\eta}{4}\right) \]
        for some $\eta\in\gf_q$. The quadratic factor has discriminant $\eta$, so it is irreducible exactly when $(\gamma,\eta)\in\mathcal{E}_1$. In this case, $\gamma$ is the unique $\gf_q$-root and is simple. Comparing coefficients shows that the factorization holds exactly for the stated coefficient pair.

    \item If $\gamma\in\gf_q$ is a double root, the root sum forces the third root to be $-2\gamma$. Thus this case is equivalent to
            \[ f(X)=(X-\gamma)^2(X+2\gamma), \quad\text{and}\quad \gamma\in\mathcal{E}_2, \]
        since the two roots are distinct exactly when $3\gamma\ne0$. Expanding the product gives the stated coefficient pair.

    \item A triple root $\gamma$ belongs to $\gf_q$ because Frobenius fixes the unique root. The $X^2$ coefficient of $(X-\gamma)^3$ vanishes exactly when $3\gamma=0$, that is, when $\gamma\in\mathcal{E}_3$. Under this condition, $(X-\gamma)^3=X^3-\gamma^3$, giving the stated coefficient pair.

    \item If $f$ has three distinct $\gf_q$-roots, any two of them, $\gamma_1$ and $\gamma_2$, determine the third as $-\gamma_1-\gamma_2$. Thus this case is equivalent to
    \[ f(X)=(X-\gamma_1)(X-\gamma_2)(X+\gamma_1+\gamma_2), \quad\text{and}\quad (\gamma_1,\gamma_2)\in\mathcal{E}_4, \]
    where the condition defining $\mathcal{E}_4$ is exactly the distinctness of the three roots. Expanding gives the stated coefficient pair. Each cubic of this type gives exactly six ordered choices of $(\gamma_1,\gamma_2)$.
\end{enumerate}
\end{proof}

\begin{corollary}\label{cor:family-multiplicities}
   In the notation of Lemma~\ref{lem:families}, the parametrizations by $\mathcal{E}_1$, $\mathcal{E}_2$, and $\mathcal{E}_3$ are bijections onto the classes of cubics described in items~ 2), 3), and 4), respectively. The parametrization by $\mathcal{E}_4$ is exactly six-to-one onto the class of cubics described in item~5).
\end{corollary}
\begin{proof}
    Surjectivity follows from Lemma~\ref{lem:families}. For $\mathcal{E}_1$, $\gamma$ is the unique $\gf_q$-root and $\eta=4\varepsilon_1-3\gamma^2$. For $\mathcal{E}_2$ and $\mathcal{E}_3$, $\gamma$ is the unique double root and the unique triple root, respectively. Hence the first three parametrizations are bijective. For $\mathcal{E}_4$, item~5) of Lemma~\ref{lem:families} identifies the parameter pairs for each cubic with the ordered pairs of distinct roots. There are $3\cdot2=6$ such pairs.
\end{proof}

\subsection{Finite Geometry}\label{subsec:Pre_geometry}
We recall the geometric notions and results used below; see \cite[Chapter~4]{Ball2015} and \cite[Sections~2.1 and~5.2]{Hirschfeld1998} for background. The projective space \(\mathrm{PG}_n(\mathbb F_q)\) consists of the one-dimensional \(\mathbb F_q\)-subspaces of \(\mathbb F_q^{n+1}\), with a nonzero vector \(\mathbf{x}=(x_0,\ldots,x_n)\in\mathbb F_q^{n+1}\) represented by the point \([\mathbf{x}]=[x_0:\cdots:x_n]\). A projective subspace of dimension $k$ is the projectivization of a \((k+1)\)-dimensional vector subspace; in particular, lines, planes and hyperplanes have projective dimensions $1$, $2$ and $n-1$, respectively. There are $(q^{n+1}-1)/(q-1)$ points in $\mathrm{PG}_n(\mathbb F_q)$, and every line contains $q+1$ points. Two point sets are projectively equivalent if a projectivity maps one onto the other. Let \(\Pi\) be a plane in \(\mathrm{PG}_3(\mathbb F_q)\), and let \(P\) be a point outside \(\Pi\). For any point \(P'\ne P\), denote by \(\langle P,P'\rangle\) the projective line through \(P\) and \(P'\). Since this line is not contained in \(\Pi\), it meets \(\Pi\) in a unique point. The projection from \(P\) onto \(\Pi\) is the map from $\mathrm{PG}_3(\mathbb F_q)\setminus\{P\}$ to $\Pi$ that sends each point \(P'\ne P\) to $\langle P,P'\rangle\cap\Pi$. For a nonempty point set \(\mathcal{B}\subseteq\Pi\), the cone with vertex \(P\) and base \(\mathcal{B}\) is defined by $\cup_{P'\in \mathcal{B}}\langle P,P'\rangle.$ The lines \(\langle P,P'\rangle\), with \(P'\in \mathcal{B}\), are called the generators of the cone.

A projective hypersurface is defined by a nonzero homogeneous polynomial. A point on it is singular if all first partial derivatives of the defining polynomial vanish there. The hypersurface is nonsingular if it has no singular points over an algebraic closure. A nonsingular conic in $\mathrm{PG}_2(\mathbb F_q)$ is the zero set of a nonsingular homogeneous quadratic form in three variables. It consists of $q+1$ points, no three of which are collinear. An oval in $\mathrm{PG}_2(\mathbb F_q)$ is a set of $q+1$ points with no three collinear.

A quadric in $\mathrm{PG}_3(\mathbb F_q)$ is the zero set of a nonzero quadratic form over $\gf_{q}^4$. Up to projective equivalence, there are exactly two types of nonsingular quadrics: the hyperbolic quadric $Q^+(3,q)$ and the elliptic quadric $Q^-(3,q)$ \cite{Hirschfeld1998}. The hyperbolic quadric has $(q+1)^2$ points and contains $2(q+1)$ lines, called its generator lines. These lines form two families, called reguli, each containing $q+1$ lines. Distinct lines in the same regulus are disjoint, whereas lines from different reguli intersect. Every point of the quadric lies on exactly one line of each regulus. The elliptic quadric has $q^2+1$ points and contains no $\mathbb F_q$-line.

Let \(\mathcal Q\subseteq\mathrm{PG}_3(\mathbb F_q)\) be a nonsingular quadric defined by a quadratic form \(Q\), and the polarisation of \(Q\) is
    \[ b_Q(\mathrm{x},\mathrm{y})=Q(\mathrm{x}+\mathrm{y})-Q(\mathrm{x})-Q(\mathrm{y}),~\mathrm{x},\mathrm{y}\in\gf_q^4. \]
The associated bilinear form assigns to each point \(P'\in\mathrm{PG}_3(\mathbb F_q\)) corresponding to $\mathrm{p}'\in\gf_q^4$ the polar plane
    \[ P'^\perp=\{[\mathrm{x}]\in\mathrm{PG}_3(\mathbb F_q):b_Q( \mathrm{p}', \mathrm{x})=0\}.\]
For \(P\in\mathcal Q\), the tangent plane is \(T_P\mathcal Q=P^\perp\). Symmetry gives $P'\in T_P\mathcal Q$ if and only if $P\in P'^\perp$. For a hyperbolic quadric, \(T_P\mathcal Q\cap\mathcal Q\) consists of the two generators through \(P\), one from each regulus \cite{Hirschfeld1998}. Each generator line \(L\) is self-polar since its representing two-dimensional subspace \(W\) satisfies \(W\subseteq W^\perp\), and both spaces have dimension two. Consequently, every plane containing \(L\) is tangent to \(\mathcal Q\) at a unique point of \(L\).

We shall use the following two standard results concerning plane curves and ovals.
\begin{lemma}\cite{Ball2016}\label{lem:Bezout theorem}
    Let $\gf$ denote an arbitrary field and $\gf[X,Y]$ denote the polynomial ring in two variables over the field. Let $V(f)$ denote the vanishing set of $f\in\gf[X,Y]$ in $\gf^2$. If $f,g \in \gf[X,Y]$ have no common nonconstant factor, then $V(f) \cap V(g)$ contains at most $(\deg f)(\deg g)$ points.
\end{lemma}
    
\begin{lemma}\label{lem:Segre theorem}\cite{Ball2016}
    If \(q\) is odd, every oval in \(\mathrm{PG}_2(\gf_q)\) is a nonsingular conic.
\end{lemma}

We now specialize these notions to the parity-check columns of $\C_{(q,q+1,3,1)}$. Regard $\mathbb F_{q^2}^{\,2}$ as a four-dimensional vector space over $\mathbb F_q$, and identify its projectivization with $\mathrm{PG}_3(\gf_q)$. All linear combinations are taken over $\mathbb F_q$. An \(\mathbb F_q\)-linear isomorphism from $\mathbb F_{q^2}^{2}$ to $\operatorname{Hom}{\mathbb F_q}(\gf_{q^2}^{2},\mathbb F_q)$ is given by $(a,b)\mapsto\operatorname{Tr}(aX+bY)$. Consequently, every plane in $\mathrm{PG}_3(\gf_q)$ can be expressed as
    $$\operatorname{Tr}(aX+bY)=0$$
for some \((a,b)\ne(0,0)\).
For each $u\in U_{q+1}$, define $P_u$ to be one-dimensional \(\mathbb F_q\)-subspace spanned by $(u,u^2)^\top$, i.e.,
    $$P_u=\langle (u,u^2)^\top \rangle_{\gf_q}\in\mathrm{PG}_3(\gf_q),$$
and denote the the set of all $P_u$ by
    $$\mathcal{U}=\{P_u:u\in U_{q+1}\}.$$ 
The map $u\mapsto P_u$ is injective. Therefore, $|\mathcal U|=q+1$. The points of $\mathcal U$ are precisely those represented by the parity-check columns of $\C_{(q,q+1,3,1)}$. For a non-codeword $\vct v\in\gf_q^n$, its projective syndrome is the point of $\mathrm{PG}_3(\gf_q)$ represented by $\Syn(\vct v)$. By the syndrome isomorphism established above, the equivalence classes of non-codewords defined in Section~\ref{sec:Intro} correspond bijectively to these projective syndromes. The parity-check characterization of error distance then shows that $d(\vct v,\C_{(q,q+1,3,1)})$ is the least number of points of $\mathcal U$ whose projective span contains this projective syndrome. Thus covering radius can be studied through the spans of subsets of $\mathcal U$. The following bound on plane intersections will be used in the geometric arguments below.
\begin{lemma}\label{lem:plane_intersection}
    Every plane of $\mathrm{PG}_3(\gf_q)$ meets $\mathcal U$ in at most four points.
\end{lemma}
\begin{proof}
    Let $\Pi$ be an arbitrary plane of $\mathrm{PG}_3(\gf_q)$. Then $\Pi$ has an equation $\tr(aX+bY)=0,$ where $a,b\in\mathbb F_{q^2}$ are not both zero and $(X,Y)\in\mathbb F_{q^2}^{\,2}$.
    For $u\in U_{q+1}$, the point $P_u$ lies in $\Pi$ if and only if $\tr(au+bu^2)=0$.
    This condition is equivalent to $au+bu^2+\bar{a}u^{-1}+\bar{b}u^{-2}=0.$ Multiplying by $u^2$, we obtain
        \[bu^4+au^3+\bar{a}u+\bar{b}=0.\]
    The polynomial $F(X)=bX^4+aX^3+\bar{a}X+\bar{b}\in\mathbb F_{q^2}[X]$ is nonzero because $a$ and $b$ are not both zero, and its degree is at most four. Hence it has at most four roots in $U_{q+1}$. Therefore at most four parameters $u\in U_{q+1}$ give points $P_u\in\Pi$, and consequently
        \[|\Pi\cap\mathcal U|\le4.\]
\end{proof}
\begin{corollary}\label{cor:four-point-coplanarity}
    Let $u_1,u_2,u_3,u_4$ be distinct elements of $U_{q+1}$. The points $P_{u_1},P_{u_2},P_{u_3},P_{u_4}$ are coplanar in $\mathrm{PG}_3(\gf_q)$ if and only if
        \begin{equation}\label{eq:four-point-coplanarity}
            \sum_{1\le i<j\le 4}u_i u_j=0.
        \end{equation}
\end{corollary}
\begin{proof}
    Let $e_j$ be the $j$th elementary symmetric function of $u_1,\ldots,u_4$. By the proof of Lemma~\ref{lem:plane_intersection} and the distinctness of the $u_i$, the points $P_{u_i}$ are coplanar exactly when
        \[ b\prod_{i=1}^4(Z-u_i)=bZ^4+aZ^3+\overline{a}Z+\overline{b} \]
    for some $a,b\in\gf_{q^2}$ with $b\ne0$. The $Z^2$ coefficient gives $e_2=0$.

    Conversely, suppose $e_2=0$. Since $e_4\in U_{q+1}$ and $b\mapsto b^{q-1}$ is onto $U_{q+1}$, choose $b\ne0$ with $\overline{b}=be_4$. The identity $\overline{u_i}=u_i^{-1}$ gives $\overline{e_1}=e_3/e_4$, so setting $a=-be_1$ yields $\overline{a}=-be_3$. Thus the displayed identity holds.
\end{proof}

A secant of $\mathcal U$ is a projective line containing at least two distinct points of $\mathcal U$. All pairs of points of $\mathcal U$ on the same line determine a single secant. The union of these secants consists of the projective syndromes attainable by errors of weight at most two.
\begin{lemma}\label{lem:secant-bound}
    For each point $P\in\mathrm{PG}_3(\gf_q)\setminus\mathcal U$, at most three distinct secants of $\mathcal U$ pass through $P$.
\end{lemma}
\begin{proof}
    Suppose that four distinct points $P_{u_1},P_{u_2},P_{u_3},P_{u_4}$ of $\mathcal U$ lie in a plane. Suppose also that at least two secants pass through $P$, and choose two of them, denoted by $L_1$ and $L_2$. For $i=1,2$, choose two distinct points $P_{u_i},P_{u'_i}$ of $\mathcal U$ on $L_i$. The selected pairs are disjoint because the two lines intersect only at $P\notin\mathcal U$. In particular, $(u_1+u'_1,u_1 u'_1)\ne(u_2+u'_2,u_2 u'_2)$, since $u_i+u'_i$ and $u_i u'_i$ determine the unordered pair $\{u_i,u'_i\}$. Now let $L$ be any further secant through $P$. Choose two distinct points $P_u,P_{u'}$ of $\mathcal U$ on $L$. For each $i=1,2$, the lines $L$ and $L_i$ meet at $P$, so the four points $P_u,P_{u'},P_{u_i},P_{u'_i}$ are distinct and coplanar. Then Corollary~\ref{cor:four-point-coplanarity} gives
        \[\begin{cases}
            uu'+(u+u') (u_1+u'_1)+u_1 u'_1=0,\\
            uu'+(u+u') (u_2+u'_2)+u_2 u'_2=0.
        \end{cases}   \]
    Subtracting the two equations gives $(u+u')((u_1+u'_1)-(u_2+u'_2))=u_2 u'_2-u_1 u'_1$. If $u_1+u'_1=u_2+u'_2$, then $u_1 u'_1\ne u_2 u'_2$, and there is no solution. If $u_1+u'_1\ne u_2+u'_2$, the equations uniquely determine $u+u'$ and $uu'$. The roots of $X^2-(u+u')X+uu'$ then determine the unordered pair $\{u,u'\}$ and hence the line $L$. Thus, at most one further secant passes through $P$.
\end{proof}

For a nondegenerate quadratic form $Q$ on $\mathbb{F}_q^n$, the full orthogonal group $\operatorname{O}(Q)$ consists of all $g \in \operatorname{GL}(\gf_q^n)$ such that $Q(gx)=Q(x)$ for all $x \in \mathbb{F}_q^n$. The Witt index is the largest dimension of a subspace of $\mathbb{F}_q^n$ on which $Q$ vanishes identically. When $n=2r+1$, the group is denoted by $\operatorname{O}(2r+1,q)$. When $n=2r$, it is denoted by $\operatorname{O}^{\varepsilon}(2r,q)$, where $\varepsilon=+1$ for Witt index $r$ and $\varepsilon=-1$ for Witt index $r-1$, see \cite{Taylor1992} for more details.
    \begin{lemma}[{\cite{Taylor1992}}]\label{lem:num_orthogroup}
        For odd $q$, the orders are given by
        \[ \left\{\begin{aligned}
            &|\operatorname{O}(2r+1,q)|= 2q^{r^2}\prod\nolimits_{i=1}^{r}(q^{2i}-1), && r\geq 0,\\
            &|\operatorname{O}^{\varepsilon}(2r,q)|= 2q^{r(r-1)}(q^r-\varepsilon)\prod\nolimits_{i=1}^{r-1}(q^{2i}-1),&& r\geq 1,\quad \varepsilon=\pm1.
        \end{aligned}\right. \]
        In particular, $|\operatorname{O}(3,q)|=2q(q^2-1)$ and $|\operatorname{O}^{-}(2,q)|=2(q+1)$.
    \end{lemma}

\section{Generalized Covering Radius}\label{sec:GCR}
In this section, we determine the generalized covering radii of \(\C_{(q,q+1,3,1)}\). We first use the projective geometry of the parity-check columns to determine the covering radius. We then show that two syndromes can require four shared parity-check columns, so \(\rho_t\) reaches \(4\) for \(t\ge2\).

\subsection{Geometric Preliminaries for Determining the Covering Radius}\label{subsec:Pre_CR}
To determine the covering radius of \(\mathcal{C}_{(q,q+1,3,1)}\), we first establish several geometric properties of the projective point set \(\mathcal U\). Recall that $w=\xi^{(q+1)/2}$ satisfying $\overline{w}=-w$. Then $w^2\in\mathbb F_q$ and $w^2$ is a nonsquare in $\mathbb F_q$. Since $\{1,w\}$ is an $\mathbb F_q$-basis of $\mathbb F_{q^2}$, every element $b\in\mathbb F_{q^2}$ can be written uniquely as $b=\beta_1+\beta_2w$, where $\beta_1,\beta_2\in\mathbb F_q$. Moreover, $\bar{b}=\beta_1-\beta_2w$ and $b^2=(\beta_1+\beta_2w)^2=\beta_1^2+\beta_2^2w^2+2\beta_1\beta_2w$. 
Now let $u\in U_{q+1}$ and $u=\mu_1+\mu_2 w$, with $\mu_1,\mu_2\in\mathbb F_q$. Then $u\bar{u}=1$ is equivalent to
    \begin{equation}\label{eqt:1}
        \mu_1^2-\mu_2^2w^2=1,
    \end{equation}
and the point $P_u$ has homogeneous coordinates
    \[ P_u = \left[ \mu_1 :\ \mu_2 : \ \mu_1^2+w^2\mu_2^2 : \ 2\mu_1\mu_2 \right]. \]
Consider the quadratic form 
    $$\mathrm{Q}_0(X_0,X_1,X_2,X_3) = X_0^2-w^2X_1^2-X_2^2+w^2X_3^2.$$
Substituting $\left[ \mu_1:\ \mu_2:\ \mu_1^2+\mu_2^2w^2:\ 2\mu_1\mu_2 \right]$ and using \eqref{eqt:1}, we get
    \[\mathrm{Q}_0(P_u)=0.\]
Hence all points of $\mathcal U$ lie on the quadric $\mathcal Q:\mathrm{Q}_0=0$.
We next show that \(\mathcal Q\) is nonsingular and is the unique quadric containing \(\mathcal U\) in the argument below.
\begin{lemma}\label{lem:uniqueQ}
    When $q\geqslant9$, $\mathcal Q$ is nonsingular and is the unique quadric of $\mathrm{PG}_3(\gf_q)$ containing $\mathcal U$.
\end{lemma}
\begin{proof}
    Since $\nabla Q_0 = (2X_0,-2w^2X_1,-2X_2,2w^2X_3)$ and $q$ is odd with $w^2\ne0$, the gradient vanishes only at the zero vector. Hence $\mathcal Q$ is nonsingular.

    To prove uniqueness, let $Q$ be a nonzero homogeneous quadratic form over $\mathbb F_q$ that vanishes on $\mathcal U$. Set
        \[Q=\alpha_1 X_0^2+\alpha_2 X_1^2+\alpha_3 X_2^2+\alpha_4 X_3^2+\alpha_5 X_0X_1+\alpha_6 X_0X_2+\alpha_7 X_0X_3+\alpha_8 X_1X_2+\alpha_9 X_1X_3+\alpha_{10} X_2X_3.\]
    where $\alpha_1,\ldots,\alpha_{10}\in\mathbb F_q$, and, set $P(X,Y)=Q(X,Y,X^2+w^2Y^2,2XY)$ and $f(X,Y)=X^2-w^2Y^2-1$.
    Then we obtain a polynomial of degree at most $4$ in $X,Y$:
     \[\begin{aligned}
        P(X,Y)={}&\alpha_3 X^4+2\alpha_{10} X^3Y+(2\alpha_3w^2+4\alpha_4)X^2Y^2+2\alpha_{10} w^2 XY^3+\alpha_3w^4Y^4\\
                &+\alpha_6 X^3+(2\alpha_7+\alpha_8)X^2Y+(\alpha_6w^2+2\alpha_9)XY^2+\alpha_8w^2 Y^3+\alpha_1 X^2+\alpha_5 XY+\alpha_2Y^2, 
    \end{aligned}\]
    and $\deg P\le4$, and $P$ vanishes at all $q+1$ $\mathbb F_q$-rational points of the affine conic $f=0$.
    The homogenization $X^2-w^2Y^2-Z^2$ defines a nonsingular conic, so $f$ is absolutely irreducible. If $f$ did not divide $P$, the two polynomials would have no common nonconstant factor. By Lemma \ref{lem:Bezout theorem}, they would then have at most $2\cdot4=8$ common zeros, contradicting $q+1>8$. Thus $f\mid P$.
    Reducing $P$ modulo $f$ using $X^2=1+w^2Y^2$ gives
    \[\begin{aligned}
        R = & (\alpha_1+\alpha_3) + (2\alpha_7+\alpha_8) Y + (\alpha_1w^2+\alpha_2+4\alpha_3w^2+4\alpha_4) Y^2 + 2w^2(\alpha_7+\alpha_8) Y^3\\
            & + 4w^2(\alpha_3w^2+\alpha_4) Y^4  + \alpha_6 X + (\alpha_5+2\alpha_{10} ) XY + 2(\alpha_6w^2+\alpha_9) XY^2 + 4\alpha_{10}w^2 XY^3.
    \end{aligned}\]
    Since $f$ is monic of degree $2$ in $X$, this is the unique remainder upon division by $f$ in $\mathbb F_q[Y][X]$. As $f\mid P$, the remainder $R$ is the zero polynomial. Comparing coefficients and using that $q$ is odd and $w^2\ne0$, we obtain $\alpha_5=\alpha_6=\alpha_7=\alpha_8=\alpha_9=\alpha_{10} =0,$ and $\alpha_3=-\alpha_1, \alpha_2=-w^2\alpha_1, \alpha_4=w^2\alpha_1.$ Consequently,
        \[ Q=\alpha_1(X_0^2-w^2X_1^2-X_2^2+w^2X_3^2)=\alpha_1Q_0. \]
    Since $Q\ne0$, we have $\alpha_1\ne0$. Therefore every quadric containing $\mathcal U$ coincides with $\mathcal Q$.
\end{proof}
Having established the nonsingularity and uniqueness of \(\mathcal Q\), we next determine its type.
\begin{lemma}\label{lem:quadric_hyperbolic}
    For every odd prime power $q$, the quadric $\mathcal Q$ is hyperbolic.
\end{lemma}
\begin{proof}
    Since $q$ is odd, the linear transform of coordinates $Y_0=X_0-X_2$, $Y_1=X_0+X_2$, $Y_2=X_1-X_3$ and $Y_3=w^2(X_1+X_3)$ is invertible over $\mathbb F_q$. In these coordinates,
        \[ \mathrm{Q}_0=X_0^2-w^2X_1^2-X_2^2+w^2X_3^2=Y_0Y_1-Y_2Y_3. \]
    Hence $\mathcal Q$ is projectively equivalent over $\mathbb F_q$ to the quadric $Y_0Y_1-Y_2Y_3=0$, which is the standard hyperbolic quadric $Q^+(3,q)$.
\end{proof}

We now turn to examine the collinearity properties of \(\mathcal U\) on \(\mathcal Q\), beginning with the case \(3\nmid(q+1)\).
\begin{lemma}\label{lem:no_3p_coline}
    When $3\nmid(q+1)$, $\mathcal U$ has no three collinear points.
\end{lemma}
\begin{proof}
    Suppose $u_1,u_2,u_3\in U_{q+1}$ are distinct. If $P_{u_1},P_{u_2},P_{u_3}$ are collinear, then the three vectors $(u_1,u_1^2)$, $(u_2,u_2^2)$, $(u_3,u_3^2)$ are linearly dependent over $\mathbb F_q$. Thus there exist $\alpha_1,\alpha_2,\alpha_3\in\mathbb F_q$, not all zero, such that
    $$\begin{cases}
        \alpha_1u_1+\alpha_2u_2+\alpha_3u_3=0,\\
        \alpha_1u_1^2+\alpha_2u_2^2+\alpha_3u_3^2=0.
    \end{cases}$$
    Taking the \(q\)-th power of the first equation gives $\alpha_1u_1^{-1}+\alpha_2u_2^{-1}+\alpha_3u_3^{-1}=0$.
    Hence the determinant
    \[\det
        \begin{pmatrix}
            u_1 & u_2 & u_3\\
            u_1^2 & u_2^2 & u_3^2\\
            u_1^{-1} & u_2^{-1} & u_3^{-1}
        \end{pmatrix}=\frac{(u_1-u_2)(u_2-u_3)(u_3-u_1)}{u_1u_2u_3}(u_1u_2+u_2u_3+u_3u_1)\]
    must vanish. 
    Since $u_1,u_2,u_3$ are distinct, we have $u_1u_2+u_2u_3+u_3u_1=0$. Applying $q$-th power once more and multiplying by $u_1u_2u_3$ yields $u_1+u_2+u_3=0$, implying $u_2u_3^{-1}=-(1+u_1u_3^{-1})$. Since $u_2u_3^{-1}\in U_{q+1}$, we have $1=u_2u_3^{-1}\overline{u_2u_3^{-1}}=(1+u_1^{-1}u_3)(1+u_1u_3^{-1})$, which is equivalent to
        \[(u_1u_3^{-1})^2+(u_1u_3^{-1})+1=0.\]
    Therefore $u_1u_3^{-1}\neq1$ has order $3$ in $U_{q+1}$. This contradicts the assumption $3\nmid(q+1)$. Hence no three points of $\mathcal U$ are collinear.
\end{proof}

We now consider the complementary case \(3\mid(q+1)\), where a subgroup of order \(3\) yields collinear triples in \(\mathcal U\). When $q\equiv 2\pmod 3$, $U_{q+1}$ contains an element $\ell$ of order $3$, that is, $\ell^3=1, \ell\ne 1, 1+\ell+\ell^2=0$. Therefore, for every $u\in U_{q+1}$, we have 
    $$(u,u^2)+(\ell u,\ell^2u^2)+(\ell^2u,\ell^4u^2)=0,$$ 
implying that the three points $P_{u}, P_{\ell u}, P_{\ell^2u}$ are collinear. Let $Z_{\ell}=\langle \ell\rangle=\{1,\ell,\ell^2\}.$ 
For each coset $u Z_{\ell}$ of $Z_{\ell}$ in $U_{q+1}$, define
    \[ L_{u Z_{\ell}} = \left\langle P_u,\ P_{\ell u},\ P_{\ell^2u} \right\rangle.\]
Then $\mathcal U$ is partitioned into $\frac{q+1}{3}$ collinear triples lying on the lines $L_{u Z_{\ell}}$. The following lemma shows that the lines \(L_{uZ_\ell}\) are precisely the generator lines of \(\mathcal Q\) containing at least two points of \(\mathcal U\).
\begin{lemma}\label{lem:3div_generators}
    Suppose that $q\equiv 2\pmod 3$, and let $\ell\in U_{q+1}$ have order $3$. For distinct $u_1,u_2\in U_{q+1}$, we have $\langle P_{u_1},P_{u_2}\rangle\subseteq\mathcal Q$ if and only if 
        $$u_1u_2^{-1}\in\{\ell,\ell^2\}.$$
    Consequently, the generator lines of $\mathcal Q$ containing at least two points of $\mathcal U$ are precisely the lines $L_{uZ_\ell}$, and
        \[ L_{uZ_\ell}\cap\mathcal U=\{P_u,P_{\ell u},P_{\ell^2u}\}. \]
\end{lemma}
\begin{proof}
    Let $b_{\mathrm{Q}_0}$ be the polarisation of $\mathrm{Q}_0$.
    For distinct $u_1,u_2\in U_{q+1}$, we have $\mathrm{Q}_0(u_i,u_i^2)=0$ for $i=1,2$. Hence $\mathrm{Q}_0\bigl( \alpha(u_1,u_1^2)+\beta(u_2,u_2^2) \bigr)=\alpha\beta\,b_{\mathrm{Q}_0}\bigl((u_1,u_1^2),(u_2,u_2^2)\bigr)$ for all $\alpha,\beta\in\mathbb F_q$. Consequently, $\langle P_{u_1},P_{u_2}\rangle\subseteq\mathcal Q$ if and only if
        \[ b_{\mathrm{Q}_0}\bigl((u_1,u_1^2),(u_2,u_2^2)\bigr)=0. \]
    In the coordinates of $\mathbb F_{q^2}^2$, we have $\mathrm{Q}_0(X,Y)=X\overline X-Y\overline Y$. Since $\overline{u_1u_2^{-1}}=u_1^{-1}u_2$, it follows that
    \[ b_{\mathrm{Q}_0}\bigl( (u_1,u_1^2),(u_2,u_2^2)\bigr)=\tr\bigl(u_1\overline{u_2}-u_1^2\overline{u_2}^{\,2}\bigr)=-(u_1u_2^{-1}+u_1^{-1}u_2-2)(u_1u_2^{-1}+u_1^{-1}u_2+1). \]
    Moreover, $u_1\ne u_2$ implies $u_1u_2^{-1}+u_1^{-1}u_2-2=\frac{(u_1u_2^{-1}-1)^2}{u_1u_2^{-1}}\ne0$.
    Therefore, $\langle P_{u_1},P_{u_2}\rangle\subseteq\mathcal Q$ iff $u_1u_2^{-1}+u_1^{-1}u_2+1=0$ iff $(u_1u_2^{-1})^2+u_1u_2^{-1}+1=0$ iff 
        $$u_1u_2^{-1}\in\{\ell,\ell^2\}.$$ 
    This proves the stated equivalence. In particular, $L_{uZ_\ell}=\langle P_u,P_{\ell u}\rangle$ is contained in $\mathcal Q$. Applying the equivalence to $P_u$ and any other point of $L_{uZ_\ell}\cap\mathcal U$ gives
        \[ L_{uZ_\ell}\cap\mathcal U=\{P_u,P_{\ell u},P_{\ell^2u}\}. \]
    Conversely, any generator line containing two distinct points of $\mathcal U$ is of this form.
\end{proof}

We continue with the case $q\equiv2\pmod3$ and describe how the lines identified in Lemma \ref{lem:3div_generators} lie within the two reguli of $\mathcal Q$. By Lemma \ref{lem:quadric_hyperbolic}, $\mathcal Q$ is hyperbolic, so its generator lines split into two reguli, each consisting of $q+1$ lines. By Lemma \ref{lem:3div_generators}, distinct cosets of $Z_\ell$ determine distinct lines whose intersections with $\mathcal U$ are disjoint triples. If two such lines intersected, the plane they span would contain at least six points of $\mathcal U$, contradicting Lemma \ref{lem:plane_intersection}. Thus the lines $L_{uZ_\ell}$ are pairwise disjoint. Since any two generator lines from different reguli intersect, pairwise disjointness forces all these lines to lie in a single regulus, which we denote by $\mathcal L$; denote the other by $\mathcal L'$. Moreover, every line of $\mathcal L'$ contains exactly one point of $\mathcal U$. This is because, by Lemma \ref{lem:3div_generators}, any generator line containing at least two points of $\mathcal U$ is one of the lines $L_{uZ_\ell}$ in $\mathcal L$. Hence each line of $\mathcal L'$ contains at most one point of $\mathcal U$. On the other hand, every point of $\mathcal U$ lies on exactly one line of $\mathcal L'$. Since $|\mathcal U|=q+1$ and $\mathcal L'$ consists of $q+1$ lines, each of these lines contains exactly one point of $\mathcal U$.

The two reguli also describe the tangent planes of $\mathcal Q$. By the tangent-plane properties recalled in Section \ref{subsec:Pre_geometry}, for every \(P_0\in\mathcal Q\),
    \[ T_{P_0}\mathcal Q=P_0^\perp, \]
where the polarity is induced by \(b_{Q_0}\). \(T_{P_0}\mathcal Q\cap\mathcal Q\) is the union of the two generator lines through \(P_0\), one belonging to \(\mathcal L\) and the other to \(\mathcal L'\). Furthermore, the symmetry of $b_{Q_0}$ gives $P\in T_{P_0}\mathcal Q$ iff $P_0\in P^\perp$ for every $P\in\mathrm{PG}_3(\gf_q)$. 
For $q\ge17$, the following lemma combines this equivalence with Lemma \ref{lem:plane_intersection} to find a collinear triple of $\mathcal U$ whose three tangent planes all avoid a prescribed point.
\begin{lemma}\label{lem:3div_goodexist}
    Suppose that $q\equiv2\pmod3$ and $q\ge17$. For every point $P\in\mathrm{PG}_3(\gf_q)$, there exists a coset $u Z_\ell$ such that
        $$P^\perp \cap \{P_u, P_{\ell u},P_{\ell^2u}\}=\emptyset.$$
\end{lemma}
\begin{proof}
    By Lemma \ref{lem:plane_intersection}, the polar plane $P^\perp$ meets $\mathcal U$ in at most four points, and so it can meet at most four of the $(q+1)/3$ disjoint triples $\{P_u,P_{\ell u},P_{\ell^2u}\}.$ Since $(q+1)/3\ge6$, at least one of these triples is disjoint from $P^\perp$, as required.
\end{proof}

Now we combine the preceding geometric results to prove that, for $q\geqslant9$ and $q\neq11$, every point of \(\mathrm{PG}_3(\gf_q)\) lies in a plane spanned by three noncollinear points of \(\mathcal U\).
\begin{lemma}\label{lem:geo_cr}
    When $q\geqslant9$ and $q\neq11$, every point of $\mathrm{PG}_3(\gf_q)$ lies in the plane spanned by three noncollinear points of $\mathcal U$.
\end{lemma}
\begin{proof} We distinguish two cases.
    \begin{itemize}
        \item \noindent\textbf{Case 1: $3\nmid(q+1)$.} We prove it by contradiction. Assume that there exists a point $P\in \mathrm{PG}_3(\gf_q)$ which does not lie in the plane spanned by any three points of $\mathcal U$. Our assumption implies \(P\notin\mathcal U\), since otherwise \(P\) and two other distinct points of \(\mathcal U\) would span a plane containing \(P\) by Lemma \ref{lem:no_3p_coline}. Choose a plane $\Pi\cong \mathrm{PG}_2(\gf_q)$ not containing $P$, and project $\mathcal U$ from $P$ onto $\Pi$, denoted by \(\pi: \mathcal U \to \Pi\). Let the image be $\mathcal O\subseteq \Pi.$
            We claim that $\mathcal O$ is an oval. 
            \begin{enumerate}
                \item We first prove that the projected points are distinct. Suppose, to the contrary, that distinct points $P_1,P_2\in\mathcal U$ satisfy $\pi(P_1)=\pi(P_2)$. Since $\pi(P_1),\pi(P_2)\in\Pi$ and $P\notin\Pi$, we have $\pi(P_1)\ne P$. Both lines $\langle P,P_1\rangle$ and $\langle P,P_2\rangle$ therefore coincide with $\langle P,\pi(P_1)\rangle$. Hence $P,P_1,P_2$ are collinear. Choose $P_3\in\mathcal U\setminus\{P_1,P_2\}$. By Lemma~\ref{lem:no_3p_coline}, $P_3\notin\langle P_1,P_2\rangle$, so $P_1,P_2,P_3$ span a plane. Consequently, $P\in\langle P_1,P_2\rangle\subseteq\langle P_1,P_2,P_3\rangle,$ contradicting our assumption on $P$. Thus the projected points are distinct.
                \item We next prove that no three points of $\mathcal O$ are collinear. Suppose, for contradiction, that three distinct points $P_1',P_2',P_3'\in\mathcal O$ lie on a common line $L\subset\Pi$. Let $P_1,P_2,P_3\in\mathcal U$ be their preimages under $\pi$, so that $\pi(P_i)=P_i'$ for $i=1,2,3$. These preimages are distinct(as proved above). Since $P\notin\Pi$ and $L\subset\Pi$, we have $P\notin L$. Thus $\Pi'=\langle P,L\rangle$ is a well-defined plane. For each $i=1,2,3$, both $P$ and $P_i'$ belong to $\Pi'$, so $\langle P,P_i\rangle=\langle P,P_i'\rangle\subseteq\Pi'$. Hence $P_1,P_2,P_3\in\Pi'$. By Lemma~\ref{lem:no_3p_coline}, these three points are not collinear, and therefore $\Pi'=\langle P_1,P_2,P_3\rangle$. Since $P\in\Pi'$, this contradicts our assumption on $P$. Consequently, no three points of $\mathcal O$ are collinear.
            \end{enumerate}
            Based on the two points above, $\mathcal O$ consists of $q+1$ points in $\mathrm{PG}_2(\gf_q)$, no three of which are collinear. Hence $\mathcal O$ is an oval. Since $q$ is odd, Lemma \ref{lem:Segre theorem} implies that every oval in $\mathrm{PG}_2(\gf_q)$ is a nonsingular conic. Therefore $\mathcal O$ lies on a conic $C\subseteq \Pi$. Define the cone with vertex $P$ and base $C$ by $\mathcal K=\cup_{P'\in C}\langle P,P'\rangle$. For every $P_u\in\mathcal U$, we have $\pi(P_u)\in\mathcal O\subseteq C$ and $P_u\in\langle P,\pi(P_u)\rangle\subseteq\mathcal K$. Hence $\mathcal U\subseteq\mathcal K$. We next verify that $\mathcal K$ is a singular quadric. Since $P\notin\Pi$, we may choose projective coordinates over $\mathbb F_q$ such that $\Pi:\ X_3=0$ and $P=[0:0:0:1]$. In these coordinates, let
                \[C=\{[x_0:x_1:x_2:0]\in\Pi:F(x_0,x_1,x_2)=0\},\]
            where $F\in\mathbb F_q[X_0,X_1,X_2]$ is a homogeneous quadratic form defining the nonsingular conic $C$. Then
                \[ \mathcal K=\{[x_0:x_1:x_2:x_3]\in\mathrm{PG}_3(\gf_q):F(x_0,x_1,x_2)=0\}. \]
            Thus $\mathcal K$ is a quadric defined by
                \[ G(X_0,X_1,X_2,X_3)=F(X_0,X_1,X_2). \]
            Since $G$ is independent of $X_3$ and its other partial derivatives are homogeneous linear forms in $X_0,X_1,X_2$, we have
                \[ G(0,0,0,1)=0, \text{ and } \nabla G(0,0,0,1)=(0,0,0,0). \]
            Therefore $P$ is a singular point of $\mathcal K$. On the other hand, $\mathcal U\subseteq\mathcal K$ and Lemma~\ref{lem:uniqueQ} imply that $\mathcal K=\mathcal Q$, contradicting the nonsingularity of $\mathcal Q$. Consequently, no point $P$ satisfying our assumption exists. Hence every point of $\mathrm{PG}_3(\gf_q)$ lies in a plane spanned by three noncollinear points of $\mathcal U$, completing the proof in the case $3\nmid(q+1)$.
        \item \noindent\textbf{Case 2: $3\mid(q+1)$.} Since \(q\) is odd and \(3\mid(q+1)\), the assumption $q\geqslant9$ and $q\neq11$ implies \(q\ge17\). Let $P\in\mathrm{PG}_3(\gf_q)$ be arbitrary. If $P$ lies on a line $L_{u Z_\ell}$, choose two distinct points of $\mathcal U$ on that line and a third point of $\mathcal U$ outside it. These three noncollinear points span a plane containing $P$. We may therefore assume that $P$ lies on none of the lines $L_{u Z_\ell}$. By Lemma \ref{lem:3div_goodexist}, there exists a coset $u Z_\ell$ such that $P^\perp\cap\{P_u,P_{\ell u},P_{\ell^2u}\}=\varnothing.$ Since $L_{u Z_\ell}$ is a generator line of the nonsingular quadric $\mathcal Q$, we have $L_{u Z_\ell}^\perp=L_{u Z_\ell}$. Thus $P\notin L_{u Z_\ell}$ implies that $P^\perp$ does not contain $L_{u Z_\ell}$, and therefore $P^\perp\cap L_{u Z_\ell}$ is a single point, denoted by $P'$. As $L_{u Z_\ell}\cap\mathcal U=\{P_u,P_{\ell u},P_{\ell^2u}\}$, we have $P'\notin\mathcal U$, otherwise it would follow from $P'\in\mathcal U$ and \(P'\in L_{uZ_\ell}\) that \(P'\in\{P_u,P_{\ell u},P_{\ell^2u}\}\); but \(P'\in P^\perp\), contradicting \(P^\perp\cap\{P_u,P_{\ell u},P_{\ell^2u}\}=\varnothing\). By symmetry of the polarisation, $P'\in P^\perp$ gives $P\in (P')^\perp=T_{P'}\mathcal Q$. Moreover, $L_{u Z_\ell}\subseteq T_{P'}\mathcal Q$ due to that \(L_{u Z_\ell}\) is a generator line of \(\mathcal Q\) and \(\mathcal Q\) is hyperbolic. Consequently,
                $$\langle P,L_{u Z_\ell}\rangle=T_{P'}\mathcal Q.$$
            And it holds that
                \[ T_{P'}\mathcal Q\cap\mathcal Q=L_{u Z_\ell}\cup L',\]
            where $L'$ is the generator line through $P'$ belonging to $\mathcal L'$.
            Let $P_{u'}$ be the unique point of $L'\cap\mathcal U$ for some $u'\in U_{q+1}$. If $P_{u'}\in L_{u Z_\ell}$, then $P_{u'}=P'$, contradicting $P'\notin\mathcal U$. Hence $P_{u'}\notin L_{u Z_\ell}$, and
                \[P\in T_{P'}\mathcal Q=\langle P_u,P_{\ell u},P_{u'}\rangle,\]
            where the three points $P_u,P_{\ell u},P_{u'}$ are distinct and noncollinear.
    \end{itemize}
\end{proof}

\subsection{Generalized Covering Radii}\label{subsec:CR}
Throughout this subsection, let $H=H_{(q,q+1,3,1)}$. For $I\subseteq\{0,\ldots,q\}$, let $H_I$ and $\langle H_I\rangle_{\gf_q}$ be as in Definition~\ref{def:tCR}. Now we determine the covering radius of $\C_{(q,q+1,3,1)}$ with odd $q$ first.
\begin{theorem}\label{thm:CR_qodd}
Let $q>3$ be an odd prime power. Then 
    $$ \rho(\C_{(q,q+1,3,1)})=\left\{
        \begin{aligned}
            4, &\quad q=5,7 \\
            3, &\quad q\geqslant9.
        \end{aligned}\right.$$
\end{theorem}
\begin{proof}
    When $q\geqslant9$ and $q\neq11$, $\rho(\C_{q,q+1,3,1})\leqslant3$ if and only if Lemma \ref{lem:geo_cr} holds. Together with the lower bound given by Lemma \ref{lem:rho_lower_bound}, the equality holds for $q\geqslant9$ and $q\neq11$. The sporadic cases of $q=5,7,11$ can be verified in Magma by its intrinsic function \textit{CoveringRadius}.
\end{proof}

The theorem below calculates the generalized covering radii of $\C_{(q,q+1,3,1)}$ for higher order.
\begin{theorem}\label{thm:tCR_qodd}
    Let $q\geqslant5$ be an odd prime power. Then, for every $t\geqslant2$,
        \[ \rho_t(\C_{(q,q+1,3,1)})=4. \]
\end{theorem}
\begin{proof}
We first prove that every one-dimensional $\mathbb F_q$-subspace $W$ of $\mathbb F_{q^2}$ contains at most two elements of $U_{q+1}$. If $x,y\in W\cap U_{q+1}$, then $x=\lambda y$ for some $\lambda\in\mathbb F_q^{*}$. The fact $x\bar x=1$ yields
    \[ 1=\N(x)=\N(\lambda y)=\lambda^{q+1}\N(y)=\lambda^2. \]
Since $q$ is odd, $\lambda\in\{1,-1\}$, so $x\in\{y,-y\}$. Therefore,
    \begin{equation}\label{eq:odd-unit-circle-intersection}
        |W\cap U_{q+1}|\le 2.
    \end{equation}
Let $\pi$ be a $\mathbb F_q$-linear projection from $\gf_{q^2}^2$ to $\mathbb F_{q^2}$, giving by $\pi(a,b)=a$ for any $(a,b)\in\gf_{q^2}^2$. Clearly, $\ker\pi=\{(0,b):b\in\mathbb F_{q^2}\}$. For $\langle H_I\rangle_{\gf_q}$ with $|I|\le 3$, the projected columns are distinct elements of $U_{q+1}$. By \eqref{eq:odd-unit-circle-intersection}, they span a space of dimension at least $|I|-1$. Rank--nullity theorem therefore gives
    \[ \dim(\langle H_I\rangle_{\gf_q}\cap \ker\pi)=\dim \langle H_I\rangle_{\gf_q}-\dim\pi(\langle H_I\rangle_{\gf_q})\le |I|-(|I|-1)=1. \]
Since $\dim \ker\pi=2$, a basis of $\ker\pi$ gives two syndromes that cannot be generated by a common set of at most three columns. Thus $\rho_2(\C_{(q,q+1,3,1)})\ge 4$. Lemma \ref{lem:t_CR_PCmatrix} yield $\rho_t(\C_{(q,q+1,3,1)})=4$ for every $t\ge 2$.
\end{proof}

\section{Deep Holes}\label{sec:DH}
In this section, we characterize all deep hole syndromes of $\C_{(q,q+1,3,1)}$ and construct explicit nonredundant coset representatives of its deep holes. By Theorem~\ref{thm:CR_qodd}, when $q>7$, the covering radius is three, so a syndrome is a deep hole syndrome precisely when it cannot be attained by an error of weight at most two. We begin with the nonzero syndromes having one zero component, for which the following lemma gives explicit criteria.

\begin{lemma}\label{lem:q_odd_axes} Let $q>7$. 
   For $b\ne 0$, the syndrome $(0,b)$ is a deep hole syndrome if and only if
   \begin{equation}\label{eq:b-axis}
      b^{\frac{q^2-1}{\gcd(4,q+1)}}\ne 1.
   \end{equation}
   For $a\ne 0$, the syndrome $(a,0)$ is a deep hole syndrome if and only if
   \begin{equation}\label{eq:a-axis}
      \chi_q^{(2)}(\N(a))=-1\quad\text{and}\quad q\not\equiv 3\pmod 8.
   \end{equation}
\end{lemma}
\begin{proof}
By Theorem~\ref{thm:CR_qodd}, $\rho(\C_{(q,q+1,3,1)})=3$. Hence a syndrome is a deep hole syndrome if and only if it is not attainable by an error of weight at most two. Note that a one weight error has two nonzero syndrome components like $(\alpha u,\alpha u^2)$ for some $\alpha\in\gf_q^*$ and $u\in U_{q+1}$, therefore neither of the syndromes considered here can arise from an error of weight one.

First, let $b\ne0$. The syndrome $(0,b)$ is attainable by an error of weight two if and only if there exist distinct $u_1,u_2\in U_{q+1}$ and $\alpha_1,\alpha_2\in\mathbb F_q^*$ such that
    $$\begin{cases}
        \alpha_1u_1+\alpha_2u_2=0,\\
        \alpha_1u_1^2+\alpha_2u_2^2=b.
    \end{cases}$$
The first equation gives
    \[ \frac{u_1}{u_2}=-\frac{\alpha_2}{\alpha_1}\in U_{q+1}\cap\mathbb F_q^*=\{1,-1\}. \]
Since $u_1\ne u_2$, we obtain $u_2=-u_1$ and $\alpha_1=\alpha_2$, implying $b=2\alpha_1u_1^2$. Thus the attainable nonzero values of $b$ form precisely the subgroup $F_q^*U_{q+1}^2$, i.e., 
    \[ \langle \xi^{\gcd(4,q+1)}\rangle. \]
Consequently, $(0,b)$ is a deep hole syndrome if and only if
    \[ b^{\frac{q^2-1}{\gcd(4,q+1)}}\ne1. \]

Now let $a\ne0$. Similarly, $(a,0)$ is attainable by an error of weight two if and only if there exist distinct $u_1,u_2\in U_{q+1}$ and $\alpha_1,\alpha_2\in\mathbb F_q^*$ such that
    $$\begin{cases}
        \alpha_1u_1+\alpha_2u_2=a,\\
        \alpha_1u_1^2+\alpha_2u_2^2=0.
    \end{cases}$$
The second equation implies
    \[ \left(\frac{u_2}{u_1}\right)^2=-\frac{\alpha_1}{\alpha_2}\in U_{q+1}\cap\mathbb F_q^*=\{1,-1\}. \]
If $(u_2/u_1)^2=1$, distinctness gives $u_2=-u_1$. Hence $\alpha_2=-\alpha_1$, $a=2\alpha_1u_1$, and $\N(a)=4\alpha_1^2$. Conversely, whenever $\N(a)$ is a square, choose $\alpha_1\in\mathbb F_q^*$ with $4\alpha_1^2=\N(a)$ and set $u_1=\frac{a}{2\alpha_1}$, $u_2=-u_1$ and $\alpha_2=-\alpha_1$. These choices give the required representation. The remaining possibility is $(u_2/u_1)^2=-1$, which occurs in $U_{q+1}$ exactly when $q\equiv3\pmod4$. In this case, $\alpha_1=\alpha_2$ and $\N(a)=\alpha_1^2\N\!\left(1+\frac{u_2}{u_1}\right)=2\alpha_1^2$. For fixed \(\alpha_1\) and \(u_1,u_2\) with \((u_2/u_1)^2=-1\), as \(u\) ranges over \(U_{q+1}\), the expression  
    \[ a=\alpha_1(uu_1+uu_2)=u\alpha_1(u_1+u_2) \]
runs through all \(a\) with \(\mathrm N(a)=2\alpha_1^2\). Thus an $a$ of nonsquare norm is attainable if and only if $q\equiv3\pmod4$ and $\chi_q^{(2)}(2)=-1$, equivalently $q\equiv3\pmod8$. Therefore, $(a,0)$ is a deep hole syndrome if and only if
    \[ \chi_q^{(2)}(\N(a))=-1 \quad \text{and} \quad q\not\equiv3\pmod8. \]
\end{proof}

Lemma~\ref{lem:q_odd_axes} settles the cases in which exactly one syndrome component is zero. We next derive a uniform attainability criterion for syndromes $(a,b)$ with $a\ne0$ and arbitrary $b\in\mathbb F_{q^2}$. For $a\in\gf_{q^2}^{*}$ and $\varepsilon_1,\varepsilon_0\in\gf_q$,
define
\begin{equation}\label{eq:R}
    G_a(\varepsilon_1,\varepsilon_0;X)=-\varepsilon_1X^2+3\varepsilon_0X+(\varepsilon_1-2\N(a))(\varepsilon_1-6\N(a)).
\end{equation}
In particular, for $b\in\gf_{q^2}$,
    \[G_a(2\N(a)+\N(b),\tr(a^2\overline b);X)=-(2\N(a)+\N(b))X^2+3\tr(a^2\overline b)X+\N(b)(\N(b)-4\N(a)).\]
The following lemma uses this polynomial, together with a cubic equation over $\mathbb F_q$, to give a necessary and sufficient condition for attainability by an error of weight at most two.
\begin{lemma}\label{lem:cubic}
Let $a\in \gf_{q^2}^*$ and $b\in \gf_{q^2}$. Then $(a,b)$ is attainable by an error of weight at most two if and only if at least one of the following conditions holds:
\begin{enumerate}
    \item $a$ and $b$ satisfy 
            \begin{equation}\label{eq:cubic_criterion_1}
                \chi_q^{(2)}(\N(a))=1\text{ and } \bigl(\tr(a^2\overline b)\bigr)^2-4\N(a)^2\N(b)=0
            \end{equation}
    \item There exists $\gamma\in\gf_q$ such that
            \begin{equation}\label{eq:cubic_criterion_2}
                \begin{cases}
                    \gamma^3-\bigl(2\N(a)+\N(b)\bigr)\gamma+\tr(a^2\overline b)=0,\\
                    \chi_q^{(2)}\bigl(G_a(2\N(a)+\N(b),\tr(a^2\overline b);\gamma)\bigr)=-1
                \end{cases}
            \end{equation}
\end{enumerate}
\end{lemma}
\begin{proof}
    The syndrome $(a,b)$ is attainable by an error of weight at most two if and only if it admits a representation $ a=\alpha_1u_1+\alpha_2u_2$, $b=\alpha_1u_1^2+\alpha_2u_2^2$, where $u_1,u_2\in U_{q+1}$ are distinct and $\alpha_1,\alpha_2\in\mathbb F_q$ are possibly zero.
    A representation with $u_2=-u_1$ gives $a=(\alpha_1-\alpha_2)u_1$, $b=(\alpha_1+\alpha_2)u_1^2$. Such a representation exists exactly when $\chi_q^{(2)}(\N(a))=1$ and $b/a^2\in\gf_q$. Indeed, choose $\gamma\in\gf_q^*$ with $\gamma^2=\N(a)$, put $u_1=a/\gamma$, $u_2=-u_1$, and set $\alpha_1=(b/u_1^2+\gamma)/2$, $\alpha_2=(b/u_1^2-\gamma)/2$. These quantities give the required representation. Since $\bigl(\tr(a^2\overline b)\bigr)^2-4\N(a)^2\N(b)=(a^2\overline b-\overline a^{\,2}b)^2$, the condition $b/a^2\in\gf_q$ is equivalent to $\bigl(\tr(a^2\overline b)\bigr)^2-4\N(a)^2\N(b)=0$. Every weight-one syndrome also belongs to this exceptional case.

    It remains to consider $\alpha_1,\alpha_2\ne 0$ and $u_1\ne\pm u_2$. Put $\gamma=\alpha_1+\alpha_2$. Then 
        $$\gamma^2-\N(a)=-\alpha_1\alpha_2\,\frac{(u_1-u_2)^2}{u_1u_2}\ne 0.$$ 
    The matrix
    \[ \begin{pmatrix}
         \gamma&a&b\\ \overline a&\gamma&a\\ \overline b&\overline a&\gamma
      \end{pmatrix}
      =\alpha_1\begin{pmatrix}1\\u_1^{-1}\\u_1^{-2}\end{pmatrix}\begin{pmatrix}1&u_1&u_1^2\end{pmatrix}
      +\alpha_2\begin{pmatrix}1\\u_2^{-1}\\u_2^{-2}\end{pmatrix}\begin{pmatrix}1&u_2&u_2^2\end{pmatrix} \]
    has determinant zero, giving $\gamma^3-\bigl(2\N(a)+\N(b)\bigr)\gamma+\tr(a^2\overline b)=0$. The relations $\gamma (u_1+u_2)-(u_1u_2)\overline a=a$ and $(u_1+u_2)a-\gamma (u_1u_2)=b$ yield
    \begin{equation}\label{eq:s-p}
        \begin{cases}
            u_1+u_2=\frac{\gamma a-\overline a b}{\gamma^2-\N(a)},\\
            u_1u_2=\frac{a^2-\gamma b}{\gamma^2-\N(a)},\\
            \N(u_1+u_2)=\frac{\gamma^2-\N(b)}{\gamma^2-\N(a)}.
        \end{cases}
    \end{equation}
    As $u_1\ne-u_2$, we have $u_1+u_2\ne 0$. The elements $u_1/(u_1+u_2)$ and $u_2/(u_1+u_2)$ are distinct conjugates with sum one and product $1/\N(u_1+u_2)$. Hence $Z^2-Z+1/\N(u_1+u_2)$ is irreducible over $\gf_q$, so
      \[ \chi_q^{(2)}\!\left(\frac{4\N(a)-\N(b)-3\gamma^2}{\gamma^2-\N(b)}\right)=-1. \]
    Writing $F(X)=X^3-\bigl(2N(a)+N(b)\bigr)X+\tr(a^2\overline b)$, direct expansion gives
    \begin{equation}\label{eq:identity}
        (X^2-\N(b))(4\N(a)-\N(b)-3X^2)=G_a(2\N(a)+\N(b),\tr(a^2\overline b);X)-3XF(X).
    \end{equation}
    Therefore $\chi_q^{(2)}\bigl(G_a(2\N(a)+\N(b),\tr(a^2\overline b);\gamma)\bigr)=-1$, proving necessity.

    Conversely, suppose that $F(\gamma)=0$ and $\chi_q^{(2)}\bigl(G_a(2\N(a)+\N(b),\tr(a^2\overline b);\gamma)\bigr)=-1$. Direct calculation gives $\N(a^2-\gamma b)=(\gamma^2-\N(a))^2$, $(\gamma a-\overline a b)\overline{a^2-\gamma b}=(\gamma^2-\N(a))\overline{\gamma a-\overline a b}$ and $\N(\gamma a-\overline a b)=(\gamma^2-\N(a))(\gamma^2-\N(b)).$
    
    If $\gamma^2-N(a)=0$, then $a^2-\gamma b=0$, whence $b=a^2/\gamma$ and $\N(b)=\N(a)=\gamma^2$; \eqref{eq:identity} would then give $G_a(2\N(a)+\N(b),\tr(a^2\overline b);\gamma)=0$, a contradiction. Thus $\gamma^2-\N(a)\ne 0$. Moreover, \eqref{eq:identity} and $F(\gamma)=0$ imply $\gamma^2-\N(b)\ne0$, since the value of $G_a$ at $\gamma$ has quadratic character $-1$ and is therefore nonzero.
    Then it holds that
        \[ \N\left(\frac{a^2-\gamma b}{\gamma^2-\N(a)}\right)=1,~
         \overline{\left(\frac{\gamma a-\overline a b}{\gamma^2-\N(a)}\right)}=\frac{\frac{\gamma a-\overline a b}{\gamma^2-\N(a)}}{\frac{a^2-\gamma b}{\gamma^2-\N(a)}}, \text{ and }
         \N\left(\frac{\gamma a-\overline a b}{\gamma^2-\N(a)}\right)=\frac{\gamma^2-\N(b)}{\gamma^2-\N(a)}\ne 0. \]
    Equation \eqref{eq:identity} shows that
        \[ \chi_q^{(2)}\!\left(1-\frac{4}{\N\left(\frac{\gamma a-\overline a b}{\gamma^2-\N(a)}\right)}\right)=\chi_q^{(2)}\bigl(G_a(2\N(a)+\N(b),\tr(a^2\overline b);\gamma)\bigr)=-1. \]
    Let $z,\overline z\in \gf_{q^2}$ be the roots of $Z^2-Z+\frac{\gamma^2-\N(a)}{\gamma^2-\N(b)}$, and set
        \[ u_1=\frac{\gamma a-\overline a b}{\gamma^2-\N(a)}z \text{ and } u_2=\frac{\gamma a-\overline a b}{\gamma^2-\N(a)}\overline z. \]
    Then $u_1,u_2\in U_{q+1}$, $u_1\ne u_2$, $u_1+u_2=\frac{\gamma a-\overline a b}{\gamma^2-\N(a)}\ne 0$, and $u_1u_2=\frac{a^2-\gamma b}{\gamma^2-\N(a)}$. The definitions give $\gamma (u_1+u_2)=a+(u_1u_2)\overline a$ and $(u_1+u_2)a-\gamma (u_1u_2)=b$. Finally, put
        \[ \alpha_1=\frac{a-\gamma u_2}{u_1-u_2} \text{ and } \alpha_2=\frac{\gamma u_1-a}{u_1-u_2}. \]
    These satisfy $\alpha_1+\alpha_2=\gamma$, $\alpha_1u_1+\alpha_2u_2=a$, and
        \[ \overline{\alpha_1}=\frac{\gamma u_1-(u_1u_2)\overline a}{u_1-u_2}=\frac{a-\gamma u_2}{u_1-u_2}=\alpha_1. \]
    Hence $\alpha_1,\alpha_2\in\gf_q$. Moreover, $\alpha_1u_1^2+\alpha_2u_2^2=(u_1+u_2)a-(u_1u_2)\gamma=b$, and $\gamma^2-\N(a)=-\alpha_1\alpha_2(u_1-u_2)^2/(u_1u_2)\ne 0$ ensures $\alpha_1,\alpha_2\ne 0$. This proves sufficiency. 
\end{proof}
Combining Theorem~\ref{thm:CR_qodd} with Lemmas~\ref{lem:q_odd_axes} and~\ref{lem:cubic}, we obtain the following characterization of all deep hole syndromes in odd characteristic.
\begin{theorem}\label{thm:odd_deep_hole_syndromes}
Let $q>7$ be an odd prime power. A syndrome $(a,b)\in\mathbb F_{q^2}^2$ is a deep hole syndrome of $\C_{(q,q+1,3,1)}$ if and only if one of the following holds:
    \begin{enumerate}
        \item $a=0$, $b\ne0$, and $b^{\frac{q^2-1}{\gcd(4,q+1)}}\ne1.$
        \item $a\ne0$, $b=0$, and $\chi_q^{(2)}(\N(a))=-1$ and $q\not\equiv3\pmod8.$
        \item $ab\ne0$, and both of the following conditions hold:
            \begin{enumerate}
                \item at least one of the two conditions holds:
                         $$\chi_q^{(2)}(\N(a))=-1 \text{  or  } \bigl(\tr(a^2\overline b)\bigr)^2-4\N(a)^2\N(b)\ne0.$$
                \item every $\gamma\in\mathbb F_q$ satisfying $\gamma^3-(2\N(a)+\N(b))\gamma+\tr(a^2\overline b)=0$ also satisfies 
                    $$\chi_q^{(2)}\!\left( G_a\bigl(2\N(a)+\N(b),\tr(a^2\overline b);\gamma\bigr)\right)\ne-1.$$
            \end{enumerate}
    \end{enumerate}
    In the last item, the condition on the roots holds automatically when the cubic has no root in $\mathbb F_q$.
\end{theorem}
\begin{proof}
    For \(q>7\), Theorem \ref{thm:CR_qodd} gives \(\rho(\C_{(q,q+1,3,1)})=3\). Hence a syndrome is a deep hole syndrome if and only if it is not attainable by an error of weight at most two. The zero syndrome is not a deep hole syndrome, and the cases in which exactly one coordinate is zero follow from Lemma \ref{lem:q_odd_axes}. Suppose now that \(ab\ne0\). Since \(\N(a)\ne0\), the negation of the first condition in Lemma \ref{lem:cubic} is
        \[ \chi_q^{(2)}(\operatorname{N}(a))=-1\quad\text{or}\quad \bigl(\tr(a^2\bar b)\bigr)^2-4\N(a)^2\N(b)\ne0. \]
    The negation of its second condition is precisely the requirement in item (3b). Thus the syndrome is unattainable by an error of weight at most two if and only if both (3a) and (3b) hold. If the cubic has no root in \(\mathbb F_q\), condition (3b) holds vacuously. This completes the proof.
\end{proof}

We now combine Lemma \ref{lem:families} with the criterion in Theorem~\ref{thm:odd_deep_hole_syndromes} to obtain an explicit description all deep hole cosets. Set 
\begin{equation}\label{eq:eta}
   \phi(z)=\frac{2+\chi_q^{(2)}(z)-\chi_q^{(2)}(z)^2}{2}=
         \begin{cases}
            0,&\chi_q^{(2)}(z)=-1,\\
            1,&\chi_q^{(2)}(z)\in\{0,1\}.
         \end{cases}
\end{equation}
For $a\in\mathbb F_{q^2}^{*}$ and $(\varepsilon_1,\varepsilon_0)\in\mathbb F_q^2$, define the following explicit subset of $\mathbb F_{q^2}$:
\begin{equation}\label{eq:fibers}
\mathcal B_a(\varepsilon_1,\varepsilon_0)=
\begin{cases}
   \left\{ \dfrac{\varepsilon_0+w\xi^{i(q+1)}}{2\bar a^{\,2}}, \dfrac{\varepsilon_0-w\xi^{i(q+1)}}{2\bar a^{\,2}} \right\}, & \varepsilon_0^2-4(\N(a))^2(\varepsilon_1-2\N(a))=\xi^{(2i+1)(q+1)}, 0\le i<\frac{(q-1)}{2},\\
   \left\{\dfrac{\varepsilon_0}{2\bar a^{\,2}}\right\}, & \varepsilon_0^2-4(\N(a))^2(\varepsilon_1-2\N(a))=0, \chi_q^{(2)}(\N(a))=-1,\\
   \varnothing, & \text{otherwise.}
\end{cases}
\end{equation}
The exponent $i$ in the first case is unique. In particular, \eqref{eq:fibers} requires no square-root choice.

Define
\begin{equation}\label{eq:B-families}
\begin{array}{@{}l@{\;}l@{\qquad}l@{\;}l@{}}
    \mathcal B_{a,0}&=\bigcup\limits_{(\varepsilon_1,\varepsilon_0)\in\mathcal E_0}\mathcal B_a(\varepsilon_1,\varepsilon_0),~&
    \mathcal B_{a,1}&=\bigcup\limits_{\substack{(\gamma,\eta)\in\mathcal E_1\\\lambda_{a,1}(\gamma,\eta)=1}}\mathcal B_a\!\left(\frac{3\gamma^2+\eta}{4},\frac{\gamma(\eta-\gamma^2)}{4}\right),\\[1ex]
    \mathcal B_{a,2}&=\bigcup\limits_{\substack{\gamma\in\mathcal E_2\\\lambda_{a,2}(\gamma)=1}}\mathcal B_a(3\gamma^2,2\gamma^3),~&
    \mathcal B_{a,3}&=\bigcup\limits_{\substack{\gamma\in\mathcal E_3\\\lambda_{a,3}(\gamma)=1}}\mathcal B_a(0,-\gamma^3),~\\[1ex]
    \multicolumn{4}{@{}l@{}}{\displaystyle
    \mathcal B_{a,4}=\bigcup\limits_{\substack{(\gamma_1,\gamma_2)\in\mathcal E_4\\\lambda_{a,4}(\gamma_1,\gamma_2)=1}}\mathcal B_a\!\left(\gamma_1^2+\gamma_1\gamma_2+\gamma_2^2,\gamma_1\gamma_2(\gamma_1+\gamma_2)\right).}
\end{array}
\end{equation}
where
    \[\begin{aligned}
        \lambda_{a,1}(\gamma,\eta)&=\phi\!\left(G_a\!\left(\frac{3\gamma^2+\eta}{4}, \frac{\gamma(\eta-\gamma^2)}{4};\gamma\right)\right),\\
        \lambda_{a,2}(\gamma)&=\phi\!\left(G_a(3\gamma^2,2\gamma^3;-2\gamma)\right)\phi\!\left(G_a(3\gamma^2,2\gamma^3;\gamma)\right),\\
        \lambda_{a,3}(\gamma)&=\phi\!\left(G_a(0,-\gamma^3;\gamma)\right),\\
        \lambda_{a,4}(\gamma_1,\gamma_2)&=\prod_{\gamma\in\{\gamma_1,\gamma_2,-(\gamma_1+\gamma_2)\}}\phi\!\left(G_a\!\left(\gamma_1^2+\gamma_1\gamma_2+\gamma_2^2,\gamma_1\gamma_2(\gamma_1+\gamma_2);\gamma\right)\right).
    \end{aligned}\]
Finally, let
    $$\mathcal B_a=\bigcup_{j=0}^{4}\mathcal B_{a,j}.$$
The constructions above convert the criterion in Theorem~\ref{thm:odd_deep_hole_syndromes} into the following explicit parametrization of all deep hole syndromes.
\begin{proposition}\label{prop:syndromes_qodd}
    When $q>7$, the complete set of deep hole syndromes is
\begin{equation}\label{eq:deep-syndromes}
    \mathcal D_q=\left\{(0,b):b\in\gf_{q^2}^*, b^{\frac{q^2-1}{\gcd(4,q+1)}}\ne1\right\}\cup\left\{(a,b):a\in\gf_{q^2}^*,\ b\in\BB_a\right\}.
\end{equation}
    For each fixed $a\ne0$, the five sets $\BB_{a,0},\ldots,\BB_{a,4}$ are pairwise disjoint. All parameter ranges in \eqref{eq:deep-syndromes} and \eqref{eq:B-families} are explicit, and all roots used in the character tests are given explicitly by the parameters.
\end{proposition}
\begin{proof}
    Lemma~\ref{lem:q_odd_axes} settles the case $a=0$, with the zero syndrome excluded. For $a\ne0$, put $\varepsilon_1=2\N(a)+\N(b)$ and $\varepsilon_0=\tr(a^2\bar b)$.  By Lemma~\ref{lem:cubic} and \eqref{eq:eta}, $(a,b)$ is a deep hole syndrome if and only if
    \begin{enumerate}
        \item $\chi_q^{(2)}(\N(a))=-1$ or $\varepsilon_0^2-4\N(a)^2(\varepsilon_1-2\N(a))\ne0$;
        \item $\phi\!\left(G_a(\varepsilon_1,\varepsilon_0;\gamma)\right)=1$ for every $\gf_q$-root $\gamma$ of $X^3-\varepsilon_1X+\varepsilon_0$.
    \end{enumerate}

    Set $t=2\bar a^{\,2}b-\varepsilon_0$. Then one can easily check that $\bar t=-t$. Besides, we have
        \[ t^2=\varepsilon_0^2-4\N(a)^2(\varepsilon_1-2\N(a)) \text{ and } b=\frac{\varepsilon_0+t}{2\bar a^{\,2}}. \]
    Since the kernal of trace is $w\gf_q$ and $w^2=\xi^{q+1}$ is a nonsquare, $\varepsilon_0^2-4\N(a)^2(\varepsilon_1-2\N(a))$ is either zero or a nonsquare. The first condition therefore gives exactly the cases in \eqref{eq:fibers}, with $\varepsilon_0^2-4\N(a)^2(\varepsilon_1-2\N(a))=0$ allowed only when $\chi_q^{(2)}(\N(a))=-1$. Conversely, substitution into \eqref{eq:fibers} recovers $\N(b)=\varepsilon_1-2\N(a)$ and $\tr(a^2\bar b)=\varepsilon_0$. Thus $\BB_a(\varepsilon_1,\varepsilon_0)$ is precisely the invariant fiber satisfying the first condition.

    Lemma~\ref{lem:families} parametrizes the cubic factorization types by $\mathcal E_0,\ldots,\mathcal E_4$. The second condition is vacuous for $\mathcal E_0$. For each remaining type, it is equivalent to $\lambda_{a,j}=1$, since $\lambda_{a,j}$ is the product of the $\{0,1\}$-valued tests over all distinct $\gf_q$-roots. Hence \eqref{eq:B-families} gives $(a,b)$ is a deep hole syndrome if and only if $b\in\cup_{j=0}^{4}\BB_{a,j}=\BB_a.$ Together with the case $a=0$, this proves \eqref{eq:deep-syndromes}.

    Finally, for fixed $a\ne0$, each $b$ uniquely determines its invariants and hence the cubic factorization type. Therefore $\BB_{a,0},\ldots,\BB_{a,4}$ are pairwise disjoint.
\end{proof}

We next normalize these syndromes under multiplication by $\gf_q^*$ and apply Lemma~\ref{lem:interpolation} to obtain representatives in the original BCH coordinates. Since $\gf_q^*=\langle \xi^{q+1}\rangle$, the elements $1,\xi,\ldots,\xi^q$ form a complete set of representatives for cosets of $\gf_q^*$ in $\gf_{q^2}^*$. Define
\begin{equation}\label{eq:E}
    \EE_q=\left\{\vct e(0,\xi^j): 0\le j\le q, \gcd(4,q+1)\nmid j\right\}\cup\left\{\vct e(\xi^j,b): 0\le j\le q, b\in\mathcal B_{\xi^j}\right\}.
\end{equation}

The following theorem describes all deep holes in terms of $\EE_q$ and establishes the completeness and nonredundancy of these coset representatives.
\begin{theorem}\label{thm:representatives}
    When $q>7$,
        \[ \DeepHoles(\C)=\bigsqcup_{\vct e\in\EE_q}\;\bigsqcup_{\alpha\in\gf_q^*}\bigl(\alpha\vct e+\C_{(q,q+1,3,1)}\bigr). \]
    The set \(\mathcal E_q\) is a complete nonredundant set of representatives of the deep holes under the equivalence relation. The vectors $\alpha\vct e$, with $\vct e\in\EE_q$ and $\alpha\in\gf_q^*$, are a complete nonredundant set of representatives of all deep hole cosets. Each displayed representative is supported on coordinates $0,1,2,3$.
\end{theorem}
\begin{proof}
    Proposition~\ref{prop:syndromes_qodd} and Lemma~\ref{lem:interpolation} identify these normalized deep hole syndromes with the vectors in $\EE_q$. The syndrome and coset correspondence then gives the disjoint union and both nonredundancy assertions. The support assertion follows from \eqref{eq:representative}.
\end{proof}

\section{Complete coset leader weight distribution}\label{sec:CLWD}
In this section, we first count the deep holes of $\mathcal C_{(q,q+1,3,1)}$ and then determine its complete coset leader weight distribution.

\begin{theorem}\label{thm:deep_hole_number}
    Let $q>7$ be an odd prime power. The numbers of projective deep hole syndromes, deep hole cosets, and deep hole vectors of $\mathcal C_{(q,q+1,3,1)}$ are 
        \[ (q+1)M_q,\quad (q^2-1)M_q \quad \text{and} \quad q^{q-3}(q^2-1)M_q, \]
    respectively. $M_q$ is given by:
    \begin{itemize}
        \item If $q=3^m$, then
                \begin{equation}\label{eq:Mq-characteristic-three}
                    M_q=\begin{cases}
                        \frac{q(5q+3)}8,&m\text{ odd},\\[2pt]
                        \frac{q(7q+5)}{12},&m\text{ even}.
                        \end{cases}
                \end{equation}
        \item If $\operatorname{char}(\gf_q)\ne3$, then
                \begin{equation}\label{eq:Mq-elliptic}
                    \begin{aligned}
                        48M_q={}&29q^2+\bigl(10+\chi_q^{(2)}(-1)-7\chi_q^{(2)}(-3)-3\chi_q^{(2)}(3)\bigr)q+\Lambda_1^2+3\Lambda_2\\
                                &+30-12\chi_q^{(2)}(-1)+2\chi_q^{(2)}(3)-6\chi_q^{(2)}(2)+6\chi_q^{(2)}(6).
                    \end{aligned}
                \end{equation}
    \end{itemize}
\end{theorem}

\begin{proof}
    By Theorem \ref{thm:CR_qodd} the projective deep hole syndromes are precisely the points outside $\mathcal U$ that lie on no secant of $\mathcal U$. Since $|\mathcal U|=q+1$, the number of projective points outside $\mathcal U$ is
        \[ |\mathrm{PG}_3(\gf_q)|-|\mathcal U|=q^3+q^2+q+1-(q+1)=q^2(q+1). \]
    By Lemma \ref{lem:secant-bound}, each point outside $\mathcal U$ lies on at most three distinct secants. For $P\notin\mathcal U$, let $n(P)$ count the distinct secants through $P$ then $n(P)\leqslant3$. Let
        \[ n_j=\sum_{P\notin\mathcal U}\binom{n(P)}j,\]
    where $j=1,2,3$. So inclusion--exclusion gives $n_1-n_2+n_3$ points outside $\mathcal U$ that lie on at least one secant. The remaining points lie outside the spans of at most two points of $\mathcal U$. Since the covering radius is three for $q>7$, these points are precisely the projective deep hole syndromes. Their number is $q^2(q+1)-(n_1-n_2+n_3)$. Define 
    \begin{equation}\label{eq:Mq-secant-inclusion}
        M_q=q^2-\frac{n_1-n_2+n_3}{q+1}.
    \end{equation}
    In what follows, we calculate $n_1$, $n_2$ and $n_3$, seperately.

    \medskip \noindent\textit{(i) Calculation of $n_1$.}
    Note that $n_1$ counts the incidences between secants and points outside $\mathcal U$. If $3\nmid(q+1)$, Lemma~\ref{lem:no_3p_coline} shows that every secant contains exactly two points of $\mathcal U$. If $3\mid(q+1)$, there exist three-point secant which can be described as follows. Let $\ell\in U_{q+1}$ have order three and use the notation $Z_\ell=\langle\ell\rangle$ and $L_{uZ_\ell}$ from Subsection \ref{subsec:Pre_CR}. Since $\mathcal U\subseteq \mathcal Q$, a line containing three points of $\mathcal U$ lies in $\mathcal Q$, as the restriction of the defining quadratic form to that line has three distinct projective zeros. By Lemma~\ref{lem:3div_generators}, the generator lines of $\mathcal Q$ containing at least two points of $\mathcal U$ are precisely the lines $L_{uZ_\ell}$, with $L_{uZ_\ell}\cap\mathcal U=\{P_u,P_{\ell u},P_{\ell^2u}\}$. Thus the three-point secants are indexed by the cosets of $Z_\ell$ in $U_{q+1}$, and each point of $\mathcal U$ lies on at most one such secant. 

    A secant containing exactly two points of \(\mathcal U\) has \((q+1)-2=q-1\) points outside \(\mathcal U\), whereas a secant containing three points of \(\mathcal U\) has \((q+1)-3=q-2\) points outside \(\mathcal U\). There are altogether \(\binom{q+1}{2}\) pairs of \(\mathcal U\)-points, and each three-point secant contains \(\binom{3}{2}=3\) such pairs. Hence the number of ordinary two-point secants is \(\binom{q+1}{2}-3s\), while the number of three-point secants is \(s\). Therefore
        \[ n_1=\left(\binom{q+1}{2}-3s\right)(q-1)+s(q-2)=\binom{q+1}{2}(q-1)-s(2q-1). \]
    If $p=3$, then $3\nmid(q+1)$ and there are no three-point secants, i.e., $s=0$. If \(p > 3\), then $3 \mid (q+1)$ if adn only if $\chi_q^{(2)}(-3) = -1$. When \(\chi_q^{(2)}(-3) = -1\), the number of three-point secants is $\frac{q+1}{3}$; when \(\chi_q^{(2)}(-3) = 1\), there are no three-point secants. Thus
	    \[ s = \frac{(1 - \chi_q^{(2)}(-3))(q+1)}{6}. \] 
    By substituting and simplifying, we have 
        \begin{equation}\label{eq:Mq-first-moment}
            \frac{n_1}{q+1}=
            \begin{cases}
                \frac{q(q-1)}2, & p=3,\\[6pt]
                \frac{q(q-1)}2-\frac{(1-\chi_q^{(2)}(-3))(2q-1)}6, & p\ne3.
            \end{cases}
        \end{equation}

    \medskip\noindent\textit{(ii) Calculation of $n_2$.}
    Note that $n_2$ counts unordered pairs of secants that intersect outside $\mathcal U$. Both secants in such a pair contain exactly two points of $\mathcal U$ because: on the one hand, the two secants are disjoint in $\mathcal U$, and on the other hand, if a secant contains three points of $\mathcal U$, then the pair would give at least five points in their plane, contradicting Lemma~\ref{lem:plane_intersection}. Conversely, let \(P_{u_1},P_{u_2},P_{u_3},P_{u_4}\in\mathcal U\) be four distinct coplanar points with no three collinear. Partition them arbitrarily into two pairs: $(\{P_{u_1},P_{u_2}\},\{P_{u_3},P_{u_4}\})$, $(\{P_{u_1},P_{u_3}\},\{P_{u_2},P_{u_4}\})$ or $(\{P_{u_1},P_{u_4}\},\{P_{u_2},P_{u_3}\})$. For each of these pairings, the two secants determined by the two pairs intersect at a point. This intersection cannot be one of the four points, for otherwise three of them would be collinear. Nor can it lie in $\mathcal U\setminus\{P_{u_1},P_{u_2},P_{u_3},P_{u_4}$\} since then the plane would contain at least five points of \(\mathcal U\), contradicting Lemma~\ref{lem:plane_intersection}. Hence the intersection lies outside \(\mathcal U\). Therefore all three pairings of the four points give exterior intersection points. Each unordered pair counted by \(n_2\) gives \(8\) ordered quadruples since the two secants themselves are unordered and the pair of points at which each secant intersects the set \(\mathcal U\) is also unordered. Thus, $n_2$ is obtained by dividing the number of admissible ordered four points by $8$, where an ordered quadruple is admissible if its four points are distinct and coplanar in \(\mathcal U\) with no three collinear.

    For an admissible ordered quadruple \((P_{u_1}, P_{u_2}, P_{u_3}, P_{u_4})\), multiplication by a common element of \(U_{q+1}\) allows us to normalize the first parameter to \(1\). Each normalized quadruple then gives \(q+1\) ordered quadruples. For a normalized quadruple \((1, u, u', u'')\), Corollary \ref{cor:four-point-coplanarity} gives 
        \[ u'' = -\frac{u u' + u + u'}{1 + u + u'} \]
    when the denominator is nonzero. Since \(u u' + u + u' = u u'\overline{(1 + u + u')}\), this value belongs to \(U_{q+1}\). There are \(q(q-1)\) ordered choices of distinct \(u, u' \in U_{q+1}\setminus\{1\}\) before exclusions, and we proceed to exclude the specific conditions $1 + u + u'=0$ and $u''=1$.

    If \(p=3\), a zero denominator would force \(u+u'=-1\) and \(uu'=1\), so \(u,u'\) would both be roots of \(X^2+X+1=(X-1)^2\). This is impossible for distinct \(u,u'\). Besides, the condition \(u''=1\) reduces to \((u-1)(u'-1)=0\), which is also impossible since \(u,u' \in U_{q+1}\setminus\{1\}\). By permuting the first three entries and renormalizing, the same argument rules out \(u''=u\) and \(u''=u'\). Furthermore, since \(p=3\), we have \(3 \nmid (q+1)\), which implies there are no collinear triples by Lemma \ref{lem:no_3p_coline}. Therefore, all \(q(q-1)\) normalized choices are admissible.

    Suppose $p\ne3$. A zero denominator implies \(u+u'=-1\) and \(uu'=1\), forcing \(u,u'\) to be the two roots of \(X^2+X+1\) in \(U_{q+1}\). The discriminant of this quadratic is \(-3\); based on the value of \(\chi_q^{(2)}(-3)\), the number of such ordered pairs is exactly \(1-\chi_q^{(2)}(-3)\). For \(u''=1\), we obtain \(u'=-\frac{2u+1}{u+2}\). This gives a value in \(U_{q+1}\) for every \(u\in U_{q+1}\setminus\{1\}\), since \(2u+1=u\overline{(u+2)}\) and \(\mathbf{N}(-2)=4 \neq 1\) guarantees \(u+2 \neq 0\). Note that, under the condition $u''=1$, the choices $u=-1$ and $u$ being a root of $X^2+4X+1$ yield $u'=1$ and $u'=u$, respectively. The quadratic $X^2+4X+1$ has discriminant $12$. Then if $\chi_q^{(2)}(3)=-1$, its two roots are conjugate in $\gf_{q^2}^*$ and have norm $1$. If $\chi_q^{(2)}(3)=1$, its roots belong to $\gf_q^*\setminus\{1,-1\}$. Therefore, it has $1-\chi_q^{(2)}(3)$ roots in $U_{q+1}$. Thus among all choices satisfying \(u''=1\), the number of valid \(u\), i.e., ordered pairs \((u, u')\), is 
        \[q - 1 - \bigl(1 - \chi_q^{(2)}(3)\bigr) - \bigl(1 - \chi_q^{(2)}(-3)\bigr) = q - 3 + \chi_q^{(2)}(3) + \chi_q^{(2)}(-3).\]
    By permutation and renormalization, the same count applies separately to $u''=u$ and $u''=u'$. Among the remaining quadruples, a collinear triple must contain \(u''\) and two of \(1, u, u'\); otherwise, if \(1, u, u'\) were collinear, we would have \(uu'+u+u'=0\), which yields \(u''=0\), a contradiction. For a triple containing $1,u,u''$, the ordered pair $(u,u'')$ consists of the two primitive cube roots $\ell,\ell^2$ in $U_{q+1}$, when they exist, and $u'$ can be any of the remaining $q+1-3=q-2$ elements. Therefore, among all normalized quadruples \((1, u, u', u'')\), the number of cases in which the three points \(\{1, u, u''\}\) are collinear is
        $$\bigl(1-\chi_q^{(2)}(-3)\bigr)(q-2).$$
    The other two choices of a collinear triple give the same count by symmetry. These cases are disjoint, since two collinear triples would put all four points on one line. Hence the number of admissible normalized choices is
        \[q(q-1)-\bigl(1-\chi_q^{(2)}(-3)\bigr)-3\bigl(q-3+\chi_q^{(2)}(3)+\chi_q^{(2)}(-3)\bigr)-3\bigl(1-\chi_q^{(2)}(-3)\bigr)(q-2).\]
    
    Above all, we get $n_2$, given by
        \begin{equation}\label{eq:Mq-second-moment}
            \frac{n_2}{q+1}=
            \begin{cases}
                \frac{q(q-1)}8, & p=3,\\[6pt]
                \frac{q^2+(3\chi_q^{(2)}(-3)-7)q+14-8\chi_q^{(2)}(-3)-3\chi_q^{(2)}(3)}8, & p\ne3.
            \end{cases}
        \end{equation}

    \medskip\noindent\textit{(iii) Calculation of $n_3$.}
    To compute \(n_3\), we characterize triples of secants that meet at a point outside \(\mathcal U\) using the pairwise orthogonality of the parameter classes associated with three pairwise disjoint pairs of points of \(\mathcal U\). Recall that $w=\xi^{\frac{q+1}{2}}$. Identify $\mathrm{PG}_1(\gf_q)$ with $U_{q+1}$ via $u=(t+w)/(t-w)$, with $t=\infty$ corresponding to $u=1$. An unordered pair $\{u_1,u_2\}$ of distinct parameters in \(U_{q+1}\) (equivalently, distinct points in \(\mathrm{PG}_1(\mathbb{F}_q)\)) corresponds to a binary homogeneous quadratic form up to a nonzero multiple, whose zeros are exactly these two points. Conversely, a nonzero binary quadratic form $F_v(X,Y)=\alpha_2 X^2+\alpha_1 XY+\alpha_0 Y^2$ with two distinct projective zeros in \(\mathrm{PG}_1(\mathbb{F}_q)\) yields an unordered pair of points. Therefore, the pair uniquely determines the projective class \([v]=[\alpha_2:\alpha_1:\alpha_0]\), implying that a parameter $[v]$ uniquely determines a secant. This is equivalent to the condition \(\chi_q^{(2)}(\alpha_1^2-4\alpha_2\alpha_0)=1\). Define a quadratic form $Q_1$ in $\gf_q^3$ as
    \begin{equation}\label{eq:Mq-quadratic-form}
        Q_1(v)=3w^4\alpha_2^2-2w^2\alpha_2\alpha_0+3\alpha_0^2-w^2\alpha_1^2=3(w^2\alpha_2-\alpha_0)^2-w^2(\alpha_1^2-4\alpha_2\alpha_0),
    \end{equation}
    and put 
        $$b_{Q_1}(v,v')=\frac{Q_1(v+v')-Q_1(v)-Q_1(v')}{2}.$$ 
    Note that the bilinear form $b_{Q_1}(v,v') = 3w^4\alpha_2\alpha_2' - w^2(\alpha_2\alpha_0' + \alpha_2'\alpha_0) + 3\alpha_0\alpha_0' - w^2\alpha_1\alpha_1'$. By setting \(\alpha_v = w^2\alpha_2 + w\alpha_1 + \alpha_0\), \(\beta_v = 2w^2\alpha_2 - 2\alpha_0\) and \(\gamma_v = w^2\alpha_2 - w\alpha_1 + \alpha_0\), we have the quadratic form 
        $$F_v(w(Z+1),Z-1)=\alpha_vZ^2+\beta_vZ+\gamma_v,$$
    and a direct calculation gives
    \begin{equation}\label{eqt:Calculation_n3_1}
        \alpha_v \gamma_{v'}+\beta_v\beta_{v'}+\gamma_v\alpha_{v'}=2b_{Q_1}(v,v').
    \end{equation}
    The roots of polynomial $F_v(w(Z+1),Z-1)$ are are exactly the two originally selected $U_{q+1}$-parameters $\{u_1,u_2\}$. By Vieta theorem we have
    \begin{equation}\label{eqt:Calculation_n3_2}
        u_1+u_2=-\frac{\beta_v}{\alpha_v}\quad\text{and}\quad u_1u_2=\frac{\gamma_v}{\alpha_v}.
    \end{equation}
    To establish the equivalence between the coplanarity of the four points \(P_{u_1}, P_{u_2}, P_{u_3}, P_{u_4}\) in \(\mathrm{PG}_3(\mathbb{F}_q)\) and the orthogonality of the parameters \([v]\) and \([v']\) corresponding to the two point pairs \(\{u_1, u_2\}\) and \(\{u_3, u_4\}\), we proceed as follows. By Corollary \ref{cor:four-point-coplanarity}, four points \(P_{u_1}, P_{u_2}, P_{u_3}, P_{u_4} \in \mathcal{U}\) are coplanar if and only if $u_1 u_2 + u_3 u_4 + (u_1 + u_2)(u_3 + u_4) = 0$.  On the other hand, each unordered pair, say \(\{u_1, u_2\}\) and \(\{u_3, u_4\}\), corresponds to the roots of \(F_v\) and \(F_{v'}\), respectively. By Vieta theorem, we have $u_1 + u_2 = -\frac{\beta_v}{\alpha_v}$, $u_1 u_2 = \frac{\gamma_v}{\alpha_v}$, $u_3 + u_4 = -\frac{\beta_{v'}}{\alpha_{v'}}$ and $u_3 u_4 = \frac{\gamma_{v'}}{\alpha_{v'}}$ Substituting these into the coplanarity condition and multiplying by \(\alpha_v \alpha_{v'}\), we obtain
        \[ \alpha_v \gamma_{v'} + \beta_v \beta_{v'} + \gamma_v \alpha_{v'} = 0. \]
    By \eqref{eqt:Calculation_n3_1}, the coplanarity condition is therefore equivalent to 
        $$b_{Q_1}(v,v') = 0.$$

    For an orthogonal triple with disjoint pairs of points in $\mathcal U$, the three secants meet pairwise. They are concurrent, since a plane containing them would contain their six distinct points in $\mathcal U$, contrary to Lemma~\ref{lem:plane_intersection}. If the common point were in $\mathcal U$, it would be distinct from the points defining at least two of these disjoint secants and would therefore lie on at least two three-point secants. This contradicts the classification in part~(i). Conversely, three distinct secants through a point outside $\mathcal U$ each have exactly two points in $\mathcal U$, and their pairs give such an orthogonal triple. Thus, three pairwise disjoint pairs of points of \(\mathcal U\) determine secants that meet at a common point outside \(\mathcal U\) if and only if their parameter classes are pairwise \(b_{Q_1}\)-orthogonal. Consequently, \(n_3\) counts the unordered triples of pairwise \(b_{Q_1}\)-orthogonal parameter classes whose corresponding point pairs are pairwise disjoint. Let \([v_1],[v_2],[v_3]\) be three distinct pairwise orthogonal projective points for \(Q_1\). We may choose representatives \(v_1,v_2,v_3\). If one representative, say \(v_1\), were isotropic, then \(v_1\) and a second representative \(v_2\) would span \(v_1^\perp\). The third representative, being orthogonal to both, would lie in \(\langle v_1\rangle\), contradicting the distinctness of the projective points. Hence none representative is isotropic. Pairwise orthogonality then makes \(v_1,v_2,v_3\) linearly independent, so they form an orthogonal basis.

    We distinguish two cases according as $p=3$ and $p\neq3$.
    \begin{itemize}
        \item Suppose $q=3^m$. If $[v]$ and $[v']$ represent the distinct pairs $\{u,u'\}$ and $\{u,u''\}$, which are the roots of \(F_v\) and \(F_{v'}\), respectively. Then \eqref{eqt:Calculation_n3_1} and \eqref{eqt:Calculation_n3_2} give
                \[ \frac{2b_{Q_1}(v,v')}{\alpha_v\alpha_{v'}}=uu'+uu''+(u+u')(u+u'')=(u-u')(u-u'')\ne0. \]
            Thus the three pairs of points corresponding to a pairwise orthogonal triple are pairwise disjoint. Under $q=3^m$, we have $Q_1(v)=-w^2(\alpha_1^2-4\alpha_2\alpha_0)$ and the determinant of \(b_{Q_1}\) is \(w^6\). Since \(w^2\) is a nonsquare, $\chi_q^{(2)}(w^6)=-1$. Moreover,
	            \[ \chi_q^{(2)}(Q_1(v)) =\chi_q^{(2)}(-w^2)\chi_q^{(2)}(\alpha_1^2-4\alpha_2\alpha_0)=-\chi_q^{(2)}(-1)\chi_q^{(2)}(\alpha_1^2-4\alpha_2\alpha_0). \]
            Hence the condition $\chi_q^{(2)}(\alpha_1^2-4\alpha_2\alpha_0)=1$ is equivalent to $\chi_q^{(2)}(Q_1(v))=-\chi_q^{(2)}(-1)$. \(q=3^m\) gives \(\chi_q^{(2)}(-1)=(-1)^m\), so equivalently
	            \[ \chi_q^{(2)}(Q_1(v))=-(-1)^m=(-1)^{m+1}.\]

            \hspace*{1em} If \(m\) is odd, then for every admissible triple of distinct pairwise orthogonal projective points \(v_1,v_2,v_3\), the admissible condition gives $\chi_q^{(2)}(Q_1(v_i))=-\chi_q^{(2)}(-1)=1$ for $i=1,2,3$, implying $\prod_{i=1}^3\chi_q^{(2)}(Q_1(v_i))=1$. On the other hand, since the determinant of \(b_{Q_1}\) is a nonsquare \(w^6\), the determinant relation for an orthogonal basis gives
                \[ \prod_{i=1}^3\chi_q^{(2)}(Q_1(v_i))=\chi_q^{(2)}(w^6)=-1,\]
            a contradiction. Therefore no admissible orthogonal triple exists when \(m\) is odd, so \(n_3=0\).

            \hspace*{1em} If \(m\) is even, then for every admissible unordered triple with representatives \(v_1,v_2,v_3\), the admissible condition gives $\chi_q^{(2)}(Q_1(v_i))=-\chi_q^{(2)}(-1)=-1$ for $i=1,2,3$. So under this condition we have each \(Q_1(v_i)\) is a nonsquare and \(w^2\) is a nonsquare, then for each projective class \([v_i]\) we may choose a representative with $Q_1(v_i)=w^2$. For such representatives the three vectors remain pairwise orthogonal and form an orthogonal basis. Conversely, an unordered triple of distinct pairwise orthogonal projective classes is admissible whenever it admits representatives with \(Q_1=w^2\) since $\chi_q^{(2)}(\alpha_1^2-4\alpha_2\alpha_0)=1$ iff $\chi_q^{(2)}(Q_1(v))=-1$ when $m$ is even. Since \(Q_1\) is equivalent to \(\operatorname{diag}(w^2,w^2,w^2)\), the orthogonal group \(\operatorname{O}(Q_1)\) acts transitively on ordered orthogonal bases \((v_1,v_2,v_3)\) with \(Q_1(v_i)=w^2\). Consequently, the admissible unordered triples form a single orbit under the induced action of \(\operatorname{O}(Q_1)\) on unordered triples, and \(n_3\), the number of admissible unordered triples, is exactly the size of this orbit. Lemma \ref{lem:num_orthogroup} gives $|\operatorname{O}(Q_1)|=2q(q^2-1)$. The stabilizer of an unordered triple consists of all transformations obtained by multiplying each basis vector by an element of \(\{\pm1\}\) and then permuting the three basis vectors; it is isomorphic to \((\mathbb Z/2\mathbb Z)^3\rtimes S_3\), and hence has order \(2^3\,3!\). Therefore, for even $m$, we have
                \[ n_3=\frac{|\operatorname{O}(Q_1)|}{2^3\,3!}=\frac{2q(q^2-1)}{48}=\frac{q(q^2-1)}{24}.\]
            
            \hspace*{1em} In short, when $q=3^m$, we obtain
                \[\frac{n_3}{q+1}=
                    \begin{cases}
                        0, & m\text{ odd},\\[2pt]
                        \frac{q(q-1)}{24}, & m\text{ even}.
                    \end{cases}\]
    \item Suppose $p\ne3$. Let $T$ count unordered triples of distinct pairwise orthogonal projective classes $[v_i]$ such that each $F_{v_i}$ has two distinct zeros in $\mathrm{PG}_1(\gf_q)$. Let $T_1$ count those triples for which two of the corresponding pairs of points of $\mathcal U$ have a point in common. Then $n_3=T-T_1$.
    
        \hspace*{1em} We calculate $T_1$ first. Suppose that two of the parameter pairs are $\{u_1,u_2\}$ and $\{u_1,u_3\}$. If $[v_3]$ is the third class, by \eqref{eqt:Calculation_n3_1}, its orthogonality to the first two classes gives
            \begin{align}
                \gamma_{v_3}-(u_1+u_2)\beta_{v_3}+u_1u_2\alpha_{v_3}=0, \label{eqt:T_1_first} \\
                \gamma_{v_3}-(u_1+u_3)\beta_{v_3}+u_1u_3\alpha_{v_3}=0. \label{eqt:T_1_second}
            \end{align}
        \eqref{eqt:T_1_first} $-$ \eqref{eqt:T_1_second} gives $(u_3-u_2)\big(\beta_{v_3}-u_1\alpha_{v_3}\big)=0$. Since $u_2\ne u_3$, we have $\beta_{v_3}=u_1\alpha_{v_3}$. Replacing such $\beta_{v_3}$ to \eqref{eqt:T_1_first} yields $\gamma_{v_3}=u_1^2\alpha_{v_3}$. Thus
            \[ \frac{F_{v_3}(w(Z+1),Z-1)}{\alpha_{v_3}}=Z^2+u_1Z+u_1^2. \]
        This polynomial has two distinct roots in $U_{q+1}$ precisely when $3\mid(q+1)$, or equivalently $\chi_q^{(2)}(-3)=-1$. In that case, the roots are $u_1\ell,u_1\ell^2$, where $\ell$ is as in part~(i)(i.e., Subsection \ref{subsec:Pre_CR}). For a fixed $u_1$, according to \eqref{eqt:Calculation_n3_1} and \eqref{eqt:Calculation_n3_2}, the orthogonality of the two classes corresponding to $\{u_1,u_2\}$ and $\{u_1,u_3\}$ gives $u_1u_3+(u_1+u_2)(u_1+u_3)+u_1u_2=u_1u_3+u_1^2+u_1u_3+u_1u_2+u_2u_3+u_1u_2=0$. Divising $u_1^2$ and rearranging, we have
            \[ \frac{u_3}{u_1}=-\frac{1+2(u_2/u_1)}{2+u_2/u_1}. \]
        Consider the fuction $f(x)=-\frac{1+2x}{2+x}$. For a fixed $u_1$, choosing unordered $\{u_2,u_3\}$ is equivalent to choose $\{u_2/u_1,u_3/u_1\}$, that is, $\{x,f(x)\}$. Clearly, $f(1)=-1$ and $f(-1)=1$ and its fixed points are the $1-\chi_q^{(2)}(3)$ roots of $X^2+4X+1$ in $U_{q+1}$, as counted in part~(ii). Therefore, excluding $1,-1$ and the fixed points leaves 
            $$\frac{(q+1)-2-(1-\chi_q^{(2)}(3))}{2}=\frac{q-2+\chi_q^{(2)}(3)}{2}$$ 
        unordered choices of $\{u_2,u_3\}$ for each $u_1$. When \(T_1\) is computed by fixing a common point \(u_1\), an orthogonal triple counted in \(T_1\) may be counted more than once by different common points. We claim that if the three pairs are exactly \(\{u_1,u_1\ell\}\), \(\{u_1\ell,u_1\ell^2\}\), and \(\{u_1,u_1\ell^2\}\), then it is counted once for each of these three common points when that point is fixed, and is therefore counted three times in total. Note that $f(x)$ also exchanges $\ell$ and $\ell^2$. For a fixed common point \(u_1\), a triple counted in \(T_1\) has pairs $\{u_1,u_2\}$, $\{u_1,u_3\}$ and $\{u_1\ell,u_1\ell^2\}$. It can be counted at another common point only if that point belongs to at least two of these pairs. Apart from \(u_1\), such a point must be one of \(u_2,u_3\) and must also lie in \(\{u_1\ell,u_1\ell^2\}\). Since \(f\) exchanges \(\ell\) and \(\ell^2\), this forces $\{u_2,u_3\}=\{u_1\ell,u_1\ell^2\}$, i.e., the three pairs are precisely the three two-element subsets of \(u_1Z_\ell\). Otherwise, no point other than \(u_1\) is shared by two pairs, so the triple is counted only once, namely at \(u_1\). Thus only the three points \(u_1,u_1\ell,u_1\ell^2\) can serve as repeated common points. Subtracting two extra counts for each of the $(q+1)/3$ cosets when $\chi_q^{(2)}(-3)=-1$ gives
            \[ \frac{T_1}{q+1}=\frac{\bigl(1-\chi_q^{(2)}(-3)\bigr)\bigl(3q-10+3\chi_q^{(2)}(3)\bigr)}{12}. \]
        
        \hspace*{1em} To count $T$, take $v_0=(1/(4w^2),0,-1/4)$. Then $b_{Q_1}(v_0,v)=w^2\alpha_2-\alpha_0$ and $Q_1(v_0)=1/2$. The restriction of $Q_1$ to $v_0^\perp$ has determinant character $-\chi_q^{(2)}(-1)$ and is therefore anisotropic. By Lemma \ref{lem:num_orthogroup}, the stabilizer of $v_0$ in the orthogonal group has order $|\operatorname{O}(Q_1|_{v_0^\perp})|=2(q+1)$. For an ordered orthogonal triple, choose representatives $v_i$ with $Q_1(v_i)\in\{1,w^2\}$ and express $v_0$ under the base $v_1,v_2,v_3$ by $v_0=\sum_{i=1}^3z_i v_i$. Then $\sum_{i=1}^3 Q_1(v_i) z_i^2=1/2$ and $b_{Q_1}(v_0,v_i)=Q_1(v_i) z_i$. Expression \eqref{eq:Mq-quadratic-form} and the discriminant of $F_{v_i}$ denoted by $\Delta_i$ give $Q_1(v_i)=3(w^2\alpha_2-\alpha_0)^2-w^2\Delta_i$. Since $w^2\alpha_2-\alpha_0=Q_1(v_i) z_i$, we have $\Delta_i=\frac{Q_1(v_i)\bigl(3Q_1(v_i)z_i^2-1\bigr)}{w^2}.$ For fixed $Q_1(v_i),z_i$ satisfying $\prod_{i=1}^3\chi_q^{(2)}(Q_1(v_i))=-\chi_q^{(2)}(-2)$ and $\sum_{i=1}^3 Q_1(v_i) z_i^2=1/2$, there are $2(q+1)$ ordered bases with these values because the diagonal form with entries $Q_1(v_i)$ is isometric to $Q_1$, and the isometries sending the vector with coordinates $z_i$ to $v_0$ are counted by the stabilizer of $v_0$. Set $y_i=6Q_1(v_i) z_i^2-1$, so $\sum_{i=1}^3y_i=0$. Therefore, computing the ordered orthogonal bases \((v_1,v_2,v_3)\) amounts to finding coordinates \((z_1,z_2,z_3)\) satisfying  
            \[ \sum_{i=1}^3 Q_1(v_i) z_i^2=Q_1(v_0), \]
        or equivalently, finding \((y_1,y_2,y_3)\) satisfying  
            \[ y_1+y_2+y_3=0. \]
        The discriminant of $F_{v_i}$ is then $Q_1(v_i)(y_i-1)/(2w^2)$. For it to be a nonzero square, we must have $y_i\ne1$ and $\chi_q^{(2)}(Q_1(v_i))=-\chi_q^{(2)}((y_i-1)/2)$. Then $\prod_{i=1}^3\chi_q^{(2)}(Q_1(v_i))=-\chi_q^{(2)}(-2)$ becomes
            \[ \chi_q^{(2)}\!\left(\prod_{i=1}^3(y_i-1)\right) =\chi_q^{(2)}(-1). \]
        Therefore, 
        $$\begin{aligned}
            \chi_q^{(2)}\!\left(\frac{y_i+1}{6Q_1(v_i)}\right)&=\chi_q^{(2)}(y_i+1)\chi_q^{(2)}\!\left(\frac{1}{6Q_1(v_i)}\right)=-\chi_q^{(2)}(y_i+1)\chi_q^{(2)}(y_i-1)\chi_q^{(2)}(6)\chi_q^{(2)}(2)\\
            &=-\chi_q^{(2)}(3)\chi_q^{(2)}(y_i^2-1).
        \end{aligned}$$ 
        Note that $z_i^2=(y_i+1)/6Q_1(v_i)$. For the resulting choice of $Q_1(v_i)$, the number of choices of $z_i$ is
        \begin{equation}\label{eqt:count_T_condition}
            1+\chi_q^{(2)}\!\left(\frac{y_i+1}{6Q_1(v_i)}\right)=1-\chi_q^{(2)}(3)\chi_q^{(2)}(y_i^2-1).
        \end{equation}
        Dividing by $2^3\,3!$ for the signs and orderings of the basis vectors, and imposing \eqref{eqt:count_T_condition} to each $y_i$, gives
        \begin{equation}\label{eq:Mq-triangle-sum}
            \frac{T}{q+1}=\frac1{48}\sum_{\substack{y_1+y_2+y_3=0\\y_i\ne1\ (1\le i\le3)}}\left(1+\chi_q^{(2)}(-1)\chi_q^{(2)}\!\left(\prod_{i=1}^3(y_i-1)\right)\right)\cdot\prod_{i=1}^3\bigl(1-\chi_q^{(2)}(3)\chi_q^{(2)}(y_i^2-1)\bigr).
        \end{equation}
        Next, we calculate \eqref{eq:Mq-triangle-sum}. Put 
            \[ J_q=\sum_{x,y\in\gf_q}\chi_q^{(2)}(x^2-1)\chi_q^{(2)}(y^2-1)\chi_q^{(2)}((x+y)^2-1). \]
        Since $\sum_x \chi_q^{(2)}(x^2-1)=-1$, expanding the product $\prod_i(1-\chi_q^{(2)}(3)\chi_q^{(2)}(y_i^2-1))$ over $y_1+y_2+y_3=0$ gives 
        \[\begin{aligned}
            &\sum_{\substack{y_1,y_2,y_3\in\gf_q\\y_1+y_2+y_3=0}}\prod_{i=1}^3(1-\chi_q^{(2)}(3)\chi_q^{(2)}(y_i^2-1))\\
            =&\sum_{\substack{y_1,y_2,y_3\in\gf_q\\y_1+y_2+y_3=0}}\biggl(1 - \chi_q^{(2)}(3)\sum_{i=1}^3 \chi_q^{(2)}(y_i^2-1) + \chi_q^{(2)}(3)^2\sum_{1\le i<j\le3}\chi_q^{(2)}(y_i^2-1)\chi_q^{(2)}(y_j^2-1)\\
            &~~~~~~~~~~~~~~-\chi_q^{(2)}(3)^3\prod_{i=1}^3\chi_q^{(2)}(y_i^2-1)\biggr)\\
            =&q^2+3\chi_q^{(2)}(3)q+3-\chi_q^{(2)}(3)J_q.
        \end{aligned}\]
        On the line $y_1=1$, we may write \(y_3=-1-y_2\). Expanding and summing over \(y_2\in\mathbb F_q\) gives
        $$\begin{aligned}
            &\sum_{y_2+y_3+1=0}\bigl(1-\chi_q^{(2)}(3)\chi_q^{(2)}(y_2^2-1)\bigr)\bigl(1-\chi_q^{(2)}(3)\chi_q^{(2)}(y_3^2-1)\bigr)\\
            =&q-\chi_q^{(2)}(3)\sum_{y\in\mathbb F_q}\bigl(\chi_q^{(2)}(y^2-1)+\chi_q^{(2)}((1+y)^2-1)\bigr)+\sum_{y\in\mathbb F_q}\chi_q^{(2)}((y^2-1)((y+1)^2-1))\\
            =&q+2\chi_q^{(2)}(3)+\sum_{y\in\mathbb F_q}\chi_q^{(2)}\bigl(y(y+2)(y^2-1)\bigr).
        \end{aligned}$$
        For \(y\ne0\), set $x=-1-\frac{2}{y}$. Then we have
            $$\sum_{y\in\mathbb F_q}\chi_q^{(2)}\bigl(y(y+2)(y^2-1)\bigr)=\sum_{X\in\mathbb F_q\setminus\{-1\}}\chi_q^{(2)}\bigl(x(x-1)(x+3)\bigr)=\Lambda_2-1.$$
        Thus the sum on the line \(y_1=1\) is
            \[ q+2\chi_q^{(2)}(3)+\Lambda_2-1.\]
        At each pairwise intersection of the lines $y_i=1$, the remaining coordinate is $-2$ and $1-\chi(3)\chi((-2)^2-1)=0$. Thus the first item in \eqref{eq:Mq-triangle-sum} is
            \[ \sum_{\substack{y_1+y_2+y_3=0\\y_i\ne1\ (1\le i\le3)}}\prod_{i=1}^3\bigl(1-\chi_q^{(2)}(3)\chi_q^{(2)}(y_i^2-1)\bigr)=q^2+\bigl(3\chi_q^{(2)}(3)-3\bigr)q+6-6\chi_q^{(2)}(3)-3\Lambda_2-\chi_q^{(2)}(3)J_q. \]
        For the other term in \eqref{eq:Mq-triangle-sum}, note that when $y_i\ne1$, 
            \[ \chi_q^{(2)}(y_i-1)\bigl(1-\chi_q^{(2)}(3)\chi_q^{(2)}(y_i^2-1)\bigr)=\chi_q^{(2)}(y_i-1)-\chi_q^{(2)}(3)\chi_q^{(2)}(y_i+1). \]
        Expanding the product on the plane $y_1+y_2+y_3=0$ and using Lemma \ref{lem:sum_x1x2x3eqt} gives
            \[ \begin{aligned}
                \sum_{y_1+y_2+y_3=0}\prod_{i=1}^3\bigl(\chi_q^{(2)}(y_i-1)-\chi_q^{(2)}(3)\chi_q^{(2)}(y_i+1)\bigr)=&q\chi_q^{(2)}(-1)\sum_{k=0}^3\binom{3}{k}\bigl(-\chi_q^{(2)}(3)\bigr)^k\chi_q^{(2)}(2k-3)\\
                =&2q\chi_q^{(2)}(-1)\bigl(1-\chi_q^{(2)}(-3)\bigr).
            \end{aligned} \]
        On the line $y_1=1$, since $\chi_q^{(2)}(y_1-1)-\chi_q^{(2)}(3)\chi_q^{(2)}(y_1+1)=-\chi_q^{(2)}(6)$, the sum becomes
        $$\begin{aligned}
            &-\chi_q^{(2)}(6)\,\sum_{y_2+y_3=-1}\bigl(\chi_q^{(2)}(y_2-1)-\chi_q^{(2)}(3)\chi_q^{(2)}(y_2+1)\bigr)\bigl(\chi_q^{(2)}(y_3-1)-\chi_q^{(2)}(3)\chi_q^{(2)}(y_3+1)\bigr)\\
            =&-\chi_q^{(2)}(6)\,\chi_q^{(2)}(-1)\sum_{y\in\mathbb F_q}\bigl(\chi_q^{(2)}(y-1)-\chi_q^{(2)}(3)\chi_q^{(2)}(y+1)\bigr)\bigl(\chi_q^{(2)}(y+2)-\chi_q^{(2)}(3)\chi_q^{(2)}(y)\bigr)\\
            =&-2\chi_q^{(2)}(6)\chi_q^{(2)}(-1)\bigl(\chi_q^{(2)}(3)-1\bigr).
        \end{aligned}$$
        At a pairwise intersection of these lines, the factor at the remaining coordinate $-2$ vanishes. Removing the three lines $y_i=1$ and including the factor $\chi_q^{(2)}(-1)$ from \eqref{eq:Mq-triangle-sum} gives
            \[ 2q\bigl(1-\chi_q^{(2)}(-3)\bigr)+6\chi_q^{(2)}(2)-6\chi_q^{(2)}(6). \]
        Combining the two contributions yields
            \[ \frac{48T}{q+1}=q^2+\bigl(3\chi_q^{(2)}(3)-1-2\chi_q^{(2)}(-3)\bigr)q+6-6\chi_q^{(2)}(3)+6\chi_q^{(2)}(2)-6\chi_q^{(2)}(6)-3\Lambda_2-\chi_q^{(2)}(3)J_q. \]
        Let $K(\cdot;q)$ be the Kloosterman sum in Lemma~\ref{lem:jouve-third-moment}, with nontrivial additive character $\varphi$. For $\omega\ne0$, substituting $\omega \alpha$ in $K(\omega^2;q)$ gives a sum of $\varphi(\omega(\alpha+\alpha^{-1}))$ over $\alpha\in\gf_q^*$. Since $\alpha+\alpha^{-1}=2x$ has $1+\chi_q^{(2)}(x^2-1)$ solutions and $\sum_{x\in\gf_q}\varphi(2\omega x)=0$, we obtain
            \[ K(\omega^2;q)=\sum_{x\in\gf_q}\chi_q^{(2)}(x^2-1)\varphi(2\omega x). \]
        This identity also holds for $\omega=0$, since both sides are $-1$. Cubing, summing over $\omega$, and using additive character orthogonality gives
            \[ \sum_{\omega\in\gf_q}K(\omega^2;q)^3=qJ_q. \]
        In the notation of Lemma~\ref{lem:jouve-third-moment}, $\kappa^m=\chi_q^{(2)}(-3)$. By Lemma~\ref{lem:gamma1-evaluation},
            \[ \iota_1^m+\iota_2^m=\Lambda_1^2-q(1+\kappa^m). \]
        The same lemma gives $\Lambda_1=0$ when $\chi_q^{(2)}(-3)=-1$. The third-moment formula therefore yields
        \begin{equation}\label{eq:Mq-Jouve-identity}
            \chi_q^{(2)}(3)J_q=\Lambda_1^2+q\bigl(\chi_q^{(2)}(-1)+\chi_q^{(2)}(-3)-1\bigr)+2\chi_q^{(2)}(3).
        \end{equation}
        Substituting this into the formula for $T$ and using $n_3=T-T_1$ gives
        \begin{equation}\label{eq:Mq-third-moment}
            \begin{aligned}
                \frac{48n_3}{q+1}={}&q^2+\bigl(9\chi_q^{(2)}(-3)+3\chi_q^{(2)}(3)-\chi_q^{(2)}(-1)-12\bigr)q+46+12\chi_q^{(2)}(-1)+6\chi_q^{(2)}(2)\\
                &-20\chi_q^{(2)}(3)-40\chi_q^{(2)}(-3)-6\chi_q^{(2)}(6)-\Lambda_1^2-3\Lambda_2.
            \end{aligned}
        \end{equation}
    \end{itemize}
    Finally, substituting the three counts into \eqref{eq:Mq-secant-inclusion} gives\eqref{eq:Mq-characteristic-three} for $q=3^m$. For $p\ne3$, substitution of \eqref{eq:Mq-first-moment}, \eqref{eq:Mq-second-moment}, and \eqref{eq:Mq-third-moment} into \eqref{eq:Mq-secant-inclusion} gives \eqref{eq:Mq-elliptic}.

    The last two numbers follow by the fact that each projective deep hole syndrome has $q-1$ syndrome representatives, each syndrome determines one coset, and each coset contains $|\mathcal C_{(q,q+1,3,1)}|=q^{q-3}$ vectors.
\end{proof}

\begin{theorem}\label{thm:distribution}
When $q>7$ is odd, and let $M_q$ be given by Theorem~\ref{thm:deep_hole_number}. Set $N_i=N_i(\C_{(q,q+1,3,1)})$. The complete coset leader weight distribution is
    $$(N_0,N_1,N_2,N_3)=(1,q^2-1,(q^2-1)(q^2-M_q),(q^2-1)M_q)\text{ and } N_i=0, i>3.$$
Its enumerator is
    \[ 1+(q^2-1)Z+(q^2-1)(q^2-M_q)Z^2+(q^2-1)M_qZ^3. \]
When $q=5$, its enumerator is $1+24Z+168Z^2+288Z^3+144Z^4$; and when $q=7$, its enumerator is $1+48Z+852Z^2+1488Z^3+12Z^4$, with $N_i(\C)=0$ for $i>4$.
\end{theorem}
\begin{proof}
By Theorem~\ref{thm:CR_qodd}, the projective syndromes counted in Theorem~\ref{thm:deep_hole_number} are precisely the projective deep hole syndromes. Each has $q-1$ nonzero scalar multiples, so $N_3(\C_{(q,q+1,3,1)})=(q^2-1)M_q$ by Lemma~\ref{lem:interpolation}. The BCH bound gives minimum distance at least three; hence $N_0(\C_{(q,q+1,3,1)})=1$ and $N_1(\C_{(q,q+1,3,1)})=(q+1)(q-1)=q^2-1$. Since there are $q^4$ cosets, $N_2(\C_{(q,q+1,3,1)})=q^4-N_0(\C_{(q,q+1,3,1)})-N_1(\C_{(q,q+1,3,1)})-N_3(\C_{(q,q+1,3,1)})$. The sporadic cases $q=5,7$ are obtained by MAGMA program.
\end{proof}

\begin{example}
When $q=3^2$, formula~\eqref{eq:Mq-characteristic-three} gives $M_9=\frac{9(7\cdot9+5)}{12}=51.$ By Theorem~\ref{thm:distribution}, the coset leader weight distribution of $\C_{(9,10,3,1)}$ is
     $$(N_0,N_1,N_2,N_3)=(1,80,2400,4080),N_i=0,i\geqslant4,$$
equivalently, its coset leader weight enumerator is
    \[ 1+80Z+2400Z^2+4080Z^3, \]
which coincides with the result directly computed by a MAGMA program.
\end{example}

\begin{example}
When $q=11$, we have $\sum_{x\in\gf_{11}}\chi_{11}^{(2)}(x^3+1)=0$ and $\sum_{x\in\gf_{11}}\chi_{11}^{(2)}\bigl(x(x-1)(x+3)\bigr)=-4$. Thus formula~\eqref{eq:Mq-elliptic} gives $M_{11}=307/4$. By Theorem~\ref{thm:distribution}, the coset leader weight distribution of $\C_{(11,12,3,1)}$ is
    $$(N_0,N_1,N_2,N_3)=(1,120,5310,9210),N_i=0,i\geqslant4,$$
equivalently, its coset leader weight enumerator is
    \[ 1+120Z+5310Z^2+9210Z^3. \]
which coincides with the result directly computed by a MAGMA program.
\end{example}

\section{conclusion}\label{sec:con}
For every odd prime power $q>3$, the covering radius of $\C_{(q,q+1,3,1)}$ is $4$ when $q\in\{5,7\}$ and $3$ when $q\ge 9$. Its $t$-th generalized covering radius is $4$ for every $t\ge 2$.

For $q>7$, we characterize all deep hole syndromes. We give direct criteria for syndromes with exactly one zero component and use the roots of an associated cubic when both components are nonzero. Using explicit syndrome parametrizations and Lagrange interpolation, we construct a representative word for each projective deep hole syndrome. The nonzero $\mathbb{F}_q$-multiples of these words give exactly one representative for each deep hole coset.

Counting secant incidences gives the number of projective deep hole syndromes for $q>7$. This count has a closed form depending on the parity of $m$ when $q=3^m$ and is expressed in terms of two quadratic character sums in characteristic greater than $3$. These counts, together with direct computations for $q=5$ and $q=7$, give the
complete coset leader weight distribution and its enumerator for every odd prime power $q>3$.

Extending the generalized covering-radius hierarchy, deep hole classification, and coset leader weight distribution to other families of antiprimitive BCH codes and to general linear codes remains an interesting direction for our future work.

\end{document}